\documentclass[journal]{IEEEtran}
\usepackage{xcolor}
\usepackage[T1]{fontenc}
\usepackage{pifont}
\usepackage{graphicx}
\usepackage{subcaption}
\usepackage{float}
\usepackage{url}
\ifCLASSINFOpdf
\else
\fi
\usepackage{amsmath}
\usepackage{bm}
\usepackage{amssymb}
\begin{document}
%
\title{Massive MIMO‑Aware Radio Digital Twin with 3D Ray Tracing: Fidelity-Runtime Trade‑offs}
%
%
%

\author{Marcin Pakula,       
        Pawel~Kryszkiewicz,~\IEEEmembership{Senior Member,~IEEE,}
        and~Marcin Hoffmann,~\IEEEmembership{Member,~IEEE}
\thanks{This research was funded by the Polish National Science Centre, project no. 2021/41/B/ST7/00136.
The work of Marcin Pakula was supported in part by the PhD scholarship provided by Siemens Digital Industries Software.
Authors are with Institute of Information and Communication Technology, Poznan University of Technology, Poznan, Poland. 
Corresponding author: P. Kryszkiewicz, e-mail: pawel.kryszkiewicz@put.poznan.pl}
}

%
%

\markboth{IEEE Transactions on Communications}%
{Shell \MakeLowercase{\textit{et al.}}: Bare Demo of IEEEtran.cls for IEEE Journals}
%



\maketitle

\begin{abstract}
The growing complexity of wireless networks, particularly those employing Massive MIMO, requires digital-twin solutions capable of accurately reproducing radio propagation conditions. This paper presents an automated radio-frequency digital twin (RF-DT) framework based on Wireless InSite 3D ray tracing. The framework enables automated generation of realistic propagation environments incorporating buildings derived, e.g., from OpenStreetMap data, as well as vegetation, vehicles, and pedestrians, together with extraction of channel impulse responses for multi-antenna systems. 
Ray tracing naturally provides geometry-induced spatial consistency, making it particularly suitable for Massive MIMO studies.
We investigate how ray-tracing configuration parameters and environmental fidelity affect channel characteristics and simulation runtime. The evaluation combines conventional propagation metrics with Massive MIMO-specific indicators, including channel rank, favorable propagation, and channel hardening. Furthermore, we propose a methodology for selecting ray-tracing configurations under runtime constraints by separating channel estimation error into modeling and temporal components. Finally, channel statistics derived from the proposed RF-DT are compared against real-world measurements and 3GPP-compliant stochastic channel models. The results quantify the trade-off between simulation cost and accuracy, provide practical guidelines for RF-DT configuration, and demonstrate the benefits of ray-tracing-based digital twins for realistic Massive MIMO channel modeling.
\end{abstract}

%
\IEEEpeerreviewmaketitle

\section{Introduction}
%
%
%
%
\IEEEPARstart{T}{he} growing demand for high-rate wireless data transmission~\cite{cisco2018cisco}, enforces the constant evolution of communication technologies~\cite{BANAFAA2023245}. Thus, modern mobile systems combine, e.g., transmission at different carrier frequencies, various Radio Access Technologies (RATs), and different cell sizes. Therefore, they are complex and require advanced and effective network planning along with intelligent, multi-layer management to optimally configure the whole network. 
While in the past, analytical optimization using simple network models was possible, as networks have become more complex, building mathematically tractable models and their optimization have become prohibitively challenging. 

To address these challenges, the idea of a Network Digital Twin (NDT)~\cite{DTN} has emerged. This concept involves creating a virtual replica of a communications system that allows for the simulation and analysis of its behavior under specific environmental and operational conditions. A major advantage of such a solution is the ability to evaluate different network configurations, such as the user-to-cell association or resource allocation, in a risk-free environment, where the proposed changes do not affect the physical network. This is a crucial aspect, as in contemporary networks operators often cannot test certain, more aggressive or unusual strategies due to the potential degradation of Quality of Service (QoS).
Similarly, the high-fidelity NDT serves as a risk-free sandbox for training, optimizing, and testing the different AI-driven solutions, before the implementation in the live network, as in~\cite{polese2024colosseum}.

While this ultimate goal of the NDT is well established, the definition of its internal structure is still an active field of research. For instance, in~\cite{vila2023design}, the authors proposed an NDT architecture comprising three main modules: the Data Repository, Service Mapping Models, and NDT Management. Within the Service Mapping Models module, the Propagation Model is responsible for mimicking the radio channel conditions of the twinned network. For this purpose, in that NDT, the stochastic Urban Micro (UMi) model proposed by the 3rd Generation Partnership Project (3GPP) is used~\cite{3gpp38901}.
Similarly, in~\cite{lin2021stochastic}, a stochastic, distance-only dependent path loss approach was used. 
While such a radio propagation modeling can be a justified approach for some high-grain simulation scenarios, this can result in significant errors while estimating the characteristics of the radio channel of the user placed in a specific urban environment, which are certainly dependent on, e.g., buildings, trees, etc. 
Moreover, preserving channel consistency across different user locations requires additional modeling mechanisms in stochastic approaches, whereas it follows naturally from the common propagation geometry used in ray tracing. Such consistency is important for evaluating interference and user mobility in Massive MIMO (MMIMO) systems~\cite{hoffmann2024}.

From this perspective, there is a need for NDT, which provides reliable modeling of wireless propagation. Such an NDT is sometimes referred to as a Radio Frequency DT (RF-DT). For this purpose, the 3D Ray Tracing (3D-RT)~\cite{he2019rt} has emerged as a more accurate alternative to stochastic modeling~\cite{rt_vs_sto}. 
3D-RT enables environment-specific and spatially consistent channel representations because channels at different locations are evaluated within the same deterministic propagation geometry~\cite{ju2018simulating}. However, it comes at the cost of increased computational complexity and requires a lot of input data, e.g., the geometry of surrounding buildings. The channel evaluation time of 3D-RT can be reduced by lowering the number of single ray interactions with the surroundings, like diffractions or reflections, or by simplifying the environment map. However, this can potentially result in divergence of the achieved channel properties from the real-world ones. Therefore, balancing between fidelity and runtime is one of the significant challenges for modern RF-DT.  

In the literature, there are various approaches to creating RF-DT. In~\cite{mahmud2024neural}, an RF-DT framework is presented that combines 3D-RT with a Neural Network (NN). The 3D-RT provides the essential data for the NN to predict the received power. The proposed RF-DT is built by importing geographic data from OpenStreetMap (OSM) into MATLAB, where the 3D-RT simulations are conducted. 
While the NN model achieves significant accuracy, its performance remains highly dependent on the fidelity of the training data obtained from the 3D-RT.
MATLAB 3D-RT, used in this instance, lacks scattering support, which plays a significant role in modeling real-life propagation~\cite{pascual2016importance}. Therefore, the overall received power prediction may be inaccurate, especially for the urban scenarios. Next, the authors of~\cite{testolina2024boston} proposed a framework called Boston Twin, which uses 3D models of buildings exclusively from the city of Boston and Sionna 3D-RT by Nvidia~\cite{10465179}. This limits its application to other areas. The environment model is limited only to the buildings, which can 
limit the accuracy, as in real life, obstacles such as cars, trees, and even human presence have an impact on radio propagation~\cite{ju2018simulating, chee2011foliage}. The 3D-RT parameters are, without justification, limited to 3 reflections and 1 diffraction. Moreover, the scattering effect is not included.
An interesting approach for creating scalable RF-DT is presented in~\cite{salehi2024multiverse}, which proposes the Multiverse paradigm, a few models capturing the real-world propagation at different levels of fidelity, allowing for, e.g., a coarse channel estimate if required in a very short time. Depending on the time/fidelity requirements, the configurations of RF-DT can be adjusted, e.g., in terms of the number of reflections. The authors select the appropriate RF-DT, assuming there is a constraint on the time allowed for the NDT calculations, and choose the most accurate NDT that meets this requirement. Unfortunately, the selection of this latency constraint is not discussed. 
The scene is created using the OSM database, which is imported into the Wireless InSite (WIS) 3D-RT tool. The number of reflections in the three cases presented in this article was a maximum of 3, while 1 diffraction was assumed, and no scattering was modeled.

In~\cite{aram2025site}, WIS and MATLAB 3D-RT are compared. The scenario is created by extracting OSM data and generating a map with full 3D models of buildings, considered under different layouts. Additionally, for the WIS simulations, detailed vegetation models were incorporated using the Blender OSM (BLOSM) premium add-on, which enables the import of geospatial data such as buildings and trees from OSM into Blender, which is an open-source 3D graphics software that facilitates the transfer of complex scenes to 3D-RT tools. This approach increases the realism of the simulated environment by explicitly modeling foliage objects, i.e., vegetation elements such as trees and shrubs, which affect radio propagation through additional attenuation, scattering, and diffraction.
The comparison between the considered 3D-RT tools was conducted for an identical configuration setup. Nevertheless, WIS demonstrated superior channel modeling performance, primarily due to its advanced foliage representation capabilities and its support for a larger number of diffraction mechanisms. While the paper provides interesting insight into channels generated by different 3D-RT tools, the analysis is quite limited in the number of considered parameters. Moreover, the total Digital Twin (DT) framework is not shown, reducing its potential for reproducibility and automatic DT operation.

Authors in~\cite{wang2025deeptelecom} created a DeepTelecom, a 3D NDT channel dataset. Unlike in other cases, for the indoor dataset, LIDAR scans were used to reconstruct the indoor environments. 
Then, a Large Language Model is used to integrate diverse data sources, e.g., satellite imagery and LIDAR scans, to create accurate geometric structures. The simulation using the Sionna 3D-RT engine is conducted. Importantly, DeepTelecom incorporates full MMIMO antenna arrays at both Mobile Terminals and Base stations (BSs), which wasn't included in any of the previous work presented, but is essential for 6G networks. Still, this solution lacks discussion on the proper 3D-RT parametrization for a successful DT.


As visible from the discussion above, the three most popular 3D-RT engines used for RF-DT creation in the literature are MATLAB, Sionna, and WIS. In comparative studies~\cite{2024benchmark_ray_launching}, MATLAB 3D-RT is typically the fastest engine, mainly because it simplifies propagation mechanisms by omitting diffuse scattering~(DS) and by offering only limited material modeling. WIS, in contrast, employs the X3D propagation model, which integrates Shooting and Bouncing Rays (SBR) with an adaptive path correction algorithm that refines interaction points to obtain physically consistent Transmitter (TX)-Receiver (RX) paths. Moreover, WIS supports several configurable DS models (Lambertian, Directive, and Directive with Backscatter), allowing realistic modeling of multipath richness, including spatial diversity~\cite{haneda2013dynamics, mi2023multiscenario}, a feature that becomes crucial at higher frequencies, especially in mmWave~\cite{pascual2016importance} and sub-THz bands~\cite{sheikh2019study}. Although Sionna 3D-RT is a modern, GPU-accelerated framework, it represents Non-Line-of-Sight (NLOS) components and spatial richness less precisely than WIS~\cite{2024benchmark_ray_launching}. While Sionna and MATLAB are actively evolving, WIS currently appears the most advanced, with native MMIMO support.

Although previous studies have addressed several aspects of RF-DT development, including the integration of OSM data with Wireless InSite, multi-fidelity environment modeling, vegetation modeling, and full-MIMO channel generation~\cite{salehi2024multiverse,aram2025site,wang2025deeptelecom}, important challenges remain in the systematic configuration and evaluation of ray-tracing-based digital twins. In particular, the relationship between 3D-RT configuration, simulation time, environmental detail, and channel modeling accuracy requires further investigation. This paper addresses these aspects through an automated RF-DT framework that integrates OSM-based environment generation with Wireless InSite channel simulation and supports MMIMO channel characterization. The main contributions are as follows:
\begin{itemize}
    \item We develop an automated workflow for generating RF-DT scenarios from geographical and mobility data, including 3D environments with buildings, vegetation, vehicles, and pedestrians, and supporting mobility-driven updates of objects and RX locations.
    \item We systematically evaluate how environmental detail and 3D-RT configuration parameters, e.g., the number of propagation interactions and the simulation area, affect simulation time and channel characteristics, using both conventional and MMIMO-specific metrics.
    \item We propose a methodology for selecting 3D-RT configurations under time constraints by decomposing the channel estimation error into modeling and temporal components, providing practical guidelines for RF-DT configuration.
    \item We compare RF-DT channel statistics with 3GPP stochastic channel models~\cite{3gpp38901} implemented in QuaDRiGa~\cite{jaeckel2014quadriga} and with a measurement-based reference range, identifying key differences between ray-tracing-based and stochastic modeling.
\end{itemize}

The remainder of the paper is organized as follows. Sec.~\ref{sec:Digital-Twin-Framework} provides a detailed description of the proposed RF-DT framework, outlining all its key components. Sec.~\ref{sec:Metrics} introduces the proposed set of performance metrics, which are used in Sec.~\ref{sec:3D-RT configuration} to evaluate RF-DT performance under different 3D-RT configurations. While Sec.~\ref{sec:real_time_DT} proposes the methodology and shows the numerical results for selecting the 3D-RT configuration for a real-time operation, Sec.~\ref{sec:3GPP} shows the comparison of the RF-DT framework with 3GPP statistical models and real-world measurements. Finally, the conclusions are formulated in Sec.~\ref {sec:Conclusions}.

\section{Proposed RF Digital Twin Framework}
\label{sec:Digital-Twin-Framework}

\begin{figure}[H]
\centering
\includegraphics[scale=0.13]{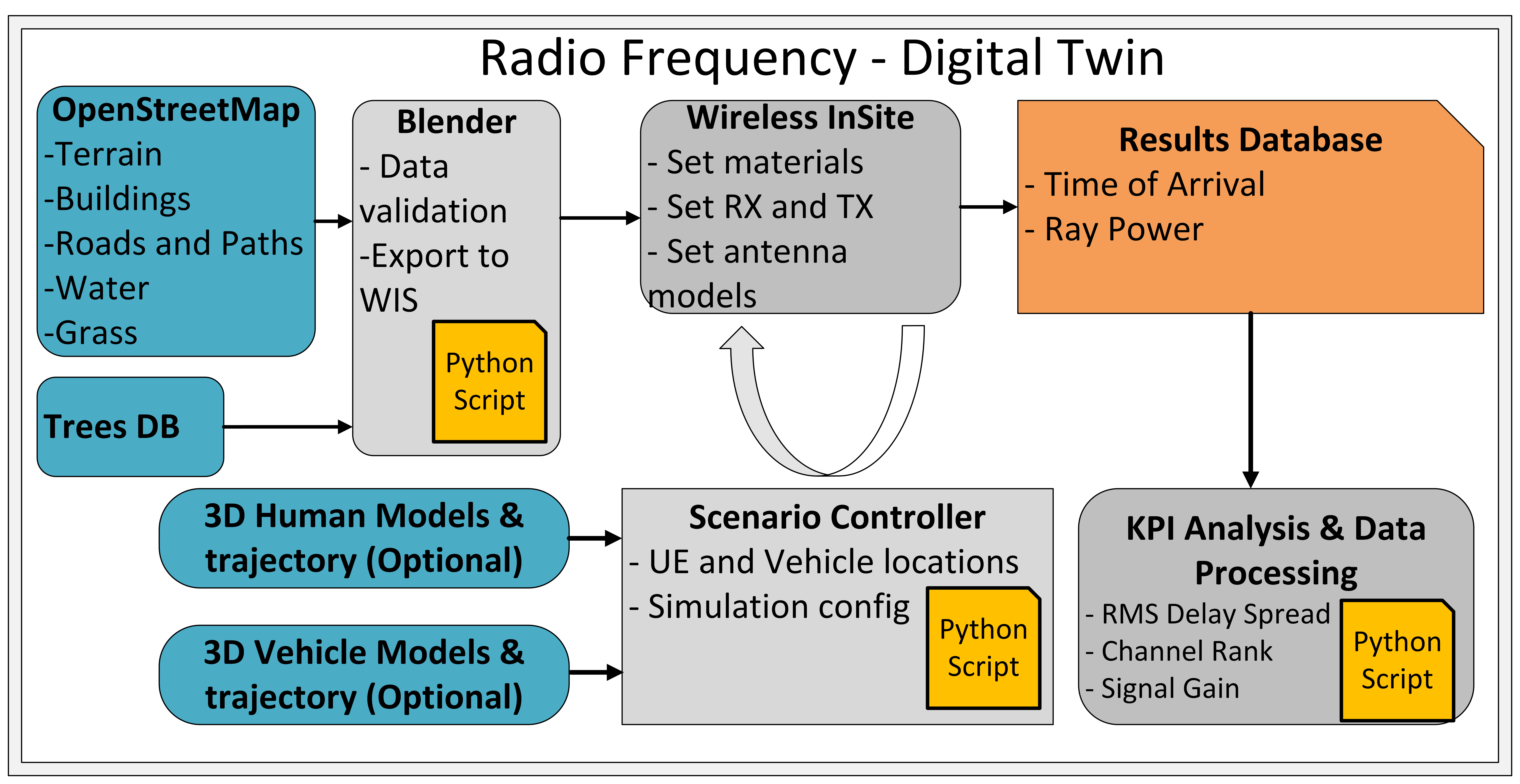} 
\caption{Diagram of the proposed RF Digital Twin framework}
\label{fig:RF-DT_diagram_specific}
\end{figure}

The creation of the proposed 3D-RT-based RF-DT is a multistage process composed of input environment model preparation, 3D-RT engine configuration and execution by the dedicated script, and results post-processing, including Key Performance Indicators (KPIs) generation. These steps are depicted in Fig.~\ref{fig:RF-DT_diagram_specific}, and will be described in the following subsections.
\subsection{Data Preparation}

The first step is the data preparation for the RF-DT Framework, represented by the blue boxes in Fig.~\ref{fig:RF-DT_diagram_specific}. To accurately model the scenario, we utilized various online databases to ensure real-world mapping with great detail. First, location-specific data from OSM is exported, covering a user-defined area. The basic layer used is the terrain layer, which replicates the differences in terrain height. For each terrain cover type, related information is exported as a binary bitmap, defining if a given location is a road, path, water, or grass. Apart from that, buildings are exported from OSM as 3D objects. Additionally, to ensure a more realistic scenario, the trees' locations and models are loaded from the Geoportal~\cite{geoportal_pl}, a database that covers the area of Poland. For other areas, if tree modeling is to be used, an appropriate database has to be obtained.  
The 3D human model is prepared as in~\cite{januszkiewicz2018analysis}. It consists of 3 prisms of calibrated electric properties representing the human torso and arms, each with 6 prism sidewalls.
Similarly, we selected the vehicle model from an online repository. Multiple models are freely available at~\cite{free3d_blender_car}. With this approach, additional vehicle types can be added simply by downloading another model from the same source. All models used in this project are prepared in ".obj" format, which is compatible with common 3D-RTs. 
The locations of vehicles and human models can be defined manually or generated automatically using external mobility data. In the proposed framework, the Simulation of Urban MObility (SUMO) \cite{alvarez2018microscopic} tool is integrated and can optionally be used to generate vehicle and pedestrian trajectories. These trajectories may be employed either to determine the positions of environmental objects in the scenario or to define an RX path for channel evaluation. Alternatively, object positions and RX locations can be configured independently of SUMO. The generated mobility data are subsequently processed by the Scenario Controller described in Sec. II-D.

\subsection{Blender converting}
The models exported from OSM are not compatible with the WIS 3D-RT. Therefore, we need to convert them to the appropriate format. For that purpose, OSM layers and tree models are processed using Blender software~\cite{blender}. While typically it is used for 3D graphic editing, it is also compatible with OSM by enabling the direct import of 3D representations of various objects, including buildings, roads, railways, bodies of water, and vegetation. For OSM terrain layers such as roads, railways, and waters, we need to make an additional conversion, from a 2D layer (a binary bitmap deciding if a given land cover is present at a given location), into a 3D object. After that, every layer is exported into a separate “.obj” format. The tree database provides the location and height of each modeled tree. The tree model consists of the trunk and the tree crown. While Geoportal provides the trees' coordinates in EPSG:2180~\cite{epsg2180} 
format, this has to be converted into latitude/longitude format. All these steps are automated using Python scripts.

\subsection{3D-RT Engine}
The 3D-RT engine is the central component of the RF-DT. It is responsible for setting up the simulation by importing proper maps, defining configurations of the 3D-RT engine, and setting up transmission and reception points. 
First, the prepared map 
is imported into 3D-RT. Then, the appropriate TXs and RXs are set according to the user's needs. RX locations may be defined individually, arranged on a grid, or placed along a specified path.
The utilized 3D-RT engine allows for multiple configurations using different maximum numbers of reflections, diffractions, and transmissions, as well as turning on/off or adjusting DS.
WIS provides three built-in DS models~\cite{DegliEsposti2007ScatteringBuildings, DegliEsposti2001DiffuseScattering}, which can be assigned to specific materials or object classes: Lambertian (uniform scattering), Directive (scattering concentrated around the specular direction), and Directive with Backscatter (additionally including rays scattered back toward the incident direction).
Moreover, the 3D-RT requires specifying the maximal number of reflections and diffractions that a new, scattered ray can undergo before reaching the RX. This has a significant impact on computational complexity; thus, much smaller values than for standard rays are possible to use.
There is also a special option to turn on attenuation by foliage. An example is Weissberger's model for tree attenuation. This results in lowering the power for rays that go through a given foliage object, in opposition to objects that reflect and diffract the rays. To set up a study, we need to define the area within the uploaded map in which the rays interactions will be considered. Too small will result in reduced channel accuracy; too large will result in unnecessarily increased computational complexity and memory utilization. This problem will be further discussed in~Sec.~\ref{sec:3D-RT configuration}. 


\subsection{Scenario Controller}
The whole Framework needs to support automated and dynamic scenario reconfiguration, such as changing the positions of human models or automatically adjusting 3D-RT parameters. Additionally, the whole process needs to be launched, alongside the appropriate results collection. These responsibilities are handled by the Scenario Controller. To perform these tasks, the Python-based Scenario Controller modifies the WIS configuration files according to the selected scenario parameters. The simulation setup can be divided into two areas: firstly, we prepare the map scenario. All 3D objects are aligned with the elevation of the terrain, including buildings, trees, vehicles, and human models. For each object, an appropriate material is assigned with electrical properties based on ITU recommendations~\cite{ITU-R_P1238-7}, except for human models, for which we choose to use the one proposed in~\cite{januszkiewicz2018analysis}. 
The Scenario Controller supports both static and mobility-aware simulations. RX paths and time-dependent object positions can be defined by the user or obtained from SUMO-generated trajectories. The trajectories may be used either to define a sequence of RX locations for channel evaluation or to update the positions of vehicles and pedestrians in the propagation environment. Consequently, the framework enables automated simulations with moving receivers, dynamic environments, or a combination of both.

The second responsibility of the Scenario Controller is handling the simulation process. Simulations are run by the wibatch command executed in the Python script, e.g., in series for different UE locations. The results are then saved to the SQL database for further processing. 


\subsection{Channel postprocessing and KPI generation}
WIS returns, per antenna and per ray, the received power, delay, and phase shift, which are post-processed to obtain the channel frequency response. 
The employed 3D-RT model returns, for the \( k \)-th TX antenna, out of \( K \) total at the BS, a set of \( N_{k,u} \) arriving multipath components to the $u$-th single-antenna User Equipment (UE). 
Following the common approach in MMIMO research~\cite{bjornson2017massive}, single-antenna UEs are considered; the extension to multi-antenna UEs is straightforward by letting $u$ index all antennas of all users.
Each component, indexed by \( i \), is characterized by its power \( P_{i,k,u} \), phase shift \( \phi_{i,k,u} \), and propagation delay \( \tau_{i,k,u} \). \( P^{(\textrm{TX})} \) is the power per TX antenna that has to be specified in WIS. Based on this information, the channel coefficient at the \( k \)-th antenna for the \( n \)-th subcarrier of frequency $f_n$ can be expressed as:
\begin{equation}
\label{eq3}
h_{n,k,u} = \sum_{i=1}^{N_{k,u}} \sqrt{\frac{P_{i,k,u}}{P^{(\textrm{TX})}}} e^{j\phi_{i,k,u}} e^{-j 2\pi f_n \tau_{i,k,u}}.
\end{equation}
Without loss of generality, in the rest of the paper, $N_{RB}$ equally spaced values of $f_n$ will be considered, related to a number of Resource Blocks (RBs) in a system. 
The path power is normalized with respect to the transmit power to get effective channel response.
Since the RF-DT depends strongly on the data sources and 3D-RT configuration, we evaluate these options after defining the KPIs below.

\section{RF channel assessment metrics}
\label{sec:Metrics}

To enable a reliable comparison between different RF-DT configurations, we propose to use a set of dedicated KPIs. These range from conventional propagation metrics to Massive MIMO-specific indicators.
\subsection{Large Scale Signal Gain}

To characterize the average channel strength experienced by a user, the Large Scale Signal Gain (LSSG) is employed. This metric averages, across all RBs, the aggregate channel power gain observed over the BS antenna array. The LSSG of $u$-th user is calculated by:
\begin{equation}
\label{eq:lssg}
LSSG_u = 10\log_{10}\left(\frac{1}{N_{RB}}\sum_{n=1}^{N_{RB}}\sum_{k=1}^{K}\left\|h_{n,k,u}\right\|^2\right).
\end{equation}
The summation over the $K$ BS antennas represents the total channel gain available before transmit-power normalization or beamforming. Since the same array is used in all considered configurations, this definition enables their direct comparison. 
\subsection{Root Mean Square Delay Spread}
\label{RMS-DS}
When the transmitted signal undergoes reflections, diffractions, and scattering from surrounding objects, its components arrive at the RX at different times and with varying power levels, resulting in temporal broadening of the received signal.
This temporal dispersion of the channel can be quantified by the Root Mean Square Delay Spread (RMS-DS)~\cite{Molisch2010Wideband}. First, the power-weighted mean delay is calculated as
\begin{equation}
\bar{\tau}_{u,k} = \frac{\sum_{i} P_{i,k,u} \cdot \tau_{i,k,u}}{\sum_{i} P_{i,k,u}}.
\end{equation}
The RMS-DS of $u$-th UE for $k$-th antenna is then computed as:
\begin{equation}
\sigma^{(\textrm{delay})}_{u,k} =\sqrt{ \frac{\sum_{i} P_{i,k,u} \cdot(\tau_{i,k,u} - \bar{\tau}_{u,k})^2}{\sum_{i} P_{i,k,u}} }.
\end{equation}
A large value of $\sigma^{(\textrm{delay})}_{u}$ indicates a high degree of delay dispersion, which can lead to intersymbol interference (ISI), possibly degrading system performance. In MMIMO setups, a higher RMS-DS may also indicate richer multipath conditions, potentially enhancing spatial diversity and reducing channel correlation, depending on the environment.

\subsection{Rician K-factor}
While statistical channel models typically focus on either line-of-sight (LOS) or NLOS conditions, in the real world, there can be multiple conditions in between. The metric that can be used to characterize this effect is \textit{Rician} $\mathcal{K}$-factor~\cite{k_factor}. We use a ray-based approximation of the Rician K-factor, defined as the ratio between the strongest resolved propagation path and the sum power of all remaining paths:
\begin{equation}
\label{rician_k_factor}
\mathcal{K}_{u,k} = \frac{\max\limits_{i} P_{i,k,u}}{\sum\limits_{i} P_{i,k,u} - \max\limits_{i} P_{i,k,u}}.
\end{equation}
A higher $\mathcal{K}$-factor indicates that the dominant path carries most of the received power, corresponding to a sparser channel~\cite{LE2019}. In contrast, a lower $\mathcal{K}$-factor means that more power is carried by reflected or scattered paths, indicating a richer multipath environment.
In an ideal LOS scenario, where only one path is present, $\mathcal{K}\to \infty$. Conversely, in an ideal Rayleigh channel where an infinite number of equally strong scattered paths are present, the $\mathcal{K} \to 0$.

\subsection{Effective Rank of the Spatial Correlation Matrix }
The effective rank of the spatial correlation matrix~\cite{bjornson2017massive} characterizes the number of significant spatial directions available in the UE-BS channel. This matrix averaged over $N_\text{RB}$ frequencies for $u$-th UE can be determined for $k_1,k_2\in \{1,...,K\}$ as
\begin{equation}
\label{eq4}
[R_u]_{{k_1,k_2}} = \frac{1}{N_\text{RB}}  \sum_{n=1}^{N_{\text{RB}}} h_{n,k_1,u} h_{n,k_2,u}^{*}
\end{equation}
where $~^*$ denotes the conjugate of a complex number.
Let the eigenvalues be ordered as $\lambda_1\geq\lambda\_2\geq\cdots\geq\lambda_K$. We define the effective channel rank as the number of eigenvalues within 20~dB of the dominant eigenvalue:
\begin{equation}
\mathrm{rank}(\mathbf{R}_u) =\max \left\{i :10\log_{10}\left(\frac{\max_j \lambda_{j}}{\lambda_i}\right)\le 20\ \mathrm{dB}\right\}
\end{equation}
In the case of a pure LOS channel, where no significant scattering or reflection occurs between the TX and RX, the rank is typically 1. Conversely, in an ideal Rayleigh channel, the rank can reach the minimum of the number of TX antennas and number of RBs. 
A higher channel rank implies a greater number of spatial directions used for transmission.

\subsection{Favorable Propagation}
The main advantage of using MMIMO is its ability to increase data throughput by transmitting multiple independent data streams simultaneously over the same frequency band, e.g., towards multiple users. The requirement is that the channels of different users are sufficiently distinct. This condition is known as Favorable Propagation (FP) requiring that~\cite{bjornson2017massive}: 
\begin{equation}
\frac{|\sum_k h^{*}_{n,k,u_1}h_{n,k,u_2}|}{
\sqrt{\sum_k |h_{n,k,u_1}|^2}\sqrt{\sum_k |h_{n,k,u_2}|^2}
} \rightarrow 0, \quad \text{as} \quad K \rightarrow \infty,
\end{equation}
for  $u_1 \neq u_2$.
This condition implies that the channel vectors become asymptotically orthogonal, i.e., users $u_1$ and $u_2$ do not interfere, as the number of antennas $K$ grows. In practical systems with a finite number of antennas and subcarriers, we compute its estimate as
\begin{equation}
\mathrm{FP}_{u_1,u_2} = \frac{1}{N_{RB}} \sum_{n}
\left|\frac{\sum_k h^{*}_{n,k,u_1}h_{n,k,u_2}}{
\sqrt{\sum_k |h_{n,k,u_1}|^2}\sqrt{\sum_k |h_{n,k,u_2}|^2}
}\right|^2
\label{eq:fp}
\end{equation}
\subsection{Channel Hardening Ratio}
\label{sec_CHR}
MMIMO systems also offer increased robustness against small-scale fading. Since the signal is transmitted from multiple antennas to a single user, a drop in signal strength on one antenna can be compensated by others. This phenomenon is known as channel hardening, where the variability of the wireless channel decreases as the number of antennas increases~\cite{bjornson2017massive}.
 This can be evaluated using the channel hardening ratio (CHR), as introduced in~\cite{gunnarsson2020channel}:
\begin{equation}
CHR_{u}=\frac{\mathrm{Var}_{n} \left[\sum_k |h_{n,k,u}|^2 \right]}{(\mathbb{E}_{n}\left[\sum_k |h_{n,k,u}|^2 \right])^2},
\label{eq:chr}
\end{equation}
where $\mathrm{Var}_n[\cdot]$ and $\mathbb{E}_n[~\cdot]$ denote the variance and expectation over multiple channel realizations at frequencies $f_n$. For a Rayleigh fading channel, CHR should equal $1/K$ thus goes to $0$ as $K \to \infty$. In the LOS channel, the value should be 0 as there is no channel gain variability among frequencies. However, the measurements in~\cite{gunnarsson2020channel} revealed much larger values between 0.25 and 1.26 for $K=32$ antennas in the outdoor environment. This can be attributed to some keyhole-like channel nature, i.e., there are many scatterings near TX or RX, but all the energy is forced through a narrow propagation path in between. Thus, there is channel fading that cannot be removed by multi-antenna channel gain combining.

\section{3D-RT configuration recommendation}
\label{sec:3D-RT configuration}
\begin{figure}[!t]
\centering

\begin{subfigure}[b]{0.49\columnwidth}
    \centering
    \includegraphics[width=\linewidth]{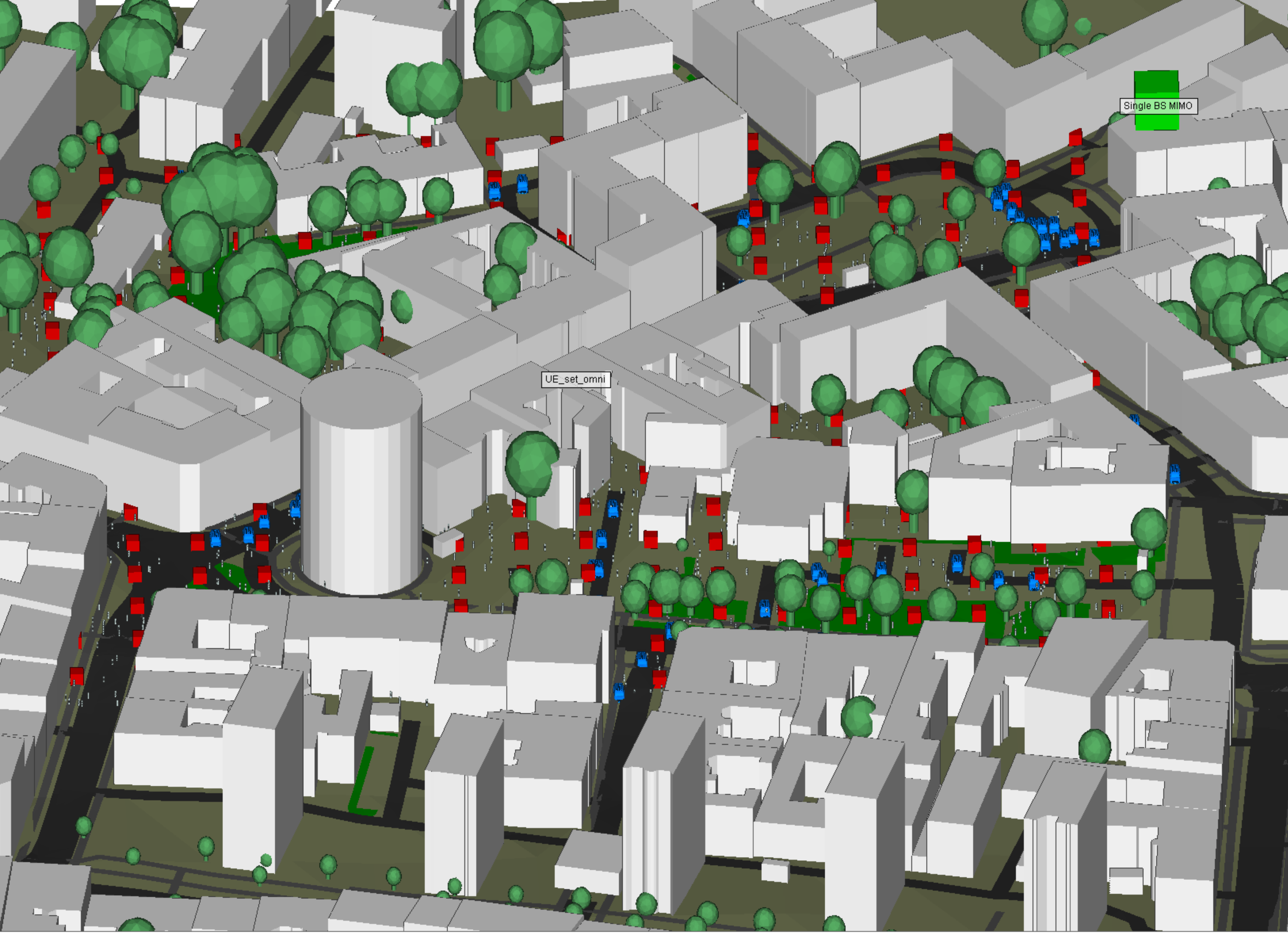}
    \caption{3D view}
    \label{fig_map_scenario_3d}
\end{subfigure}
\hfill
\begin{subfigure}[b]{0.49\columnwidth}
    \centering
    \includegraphics[width=\linewidth]{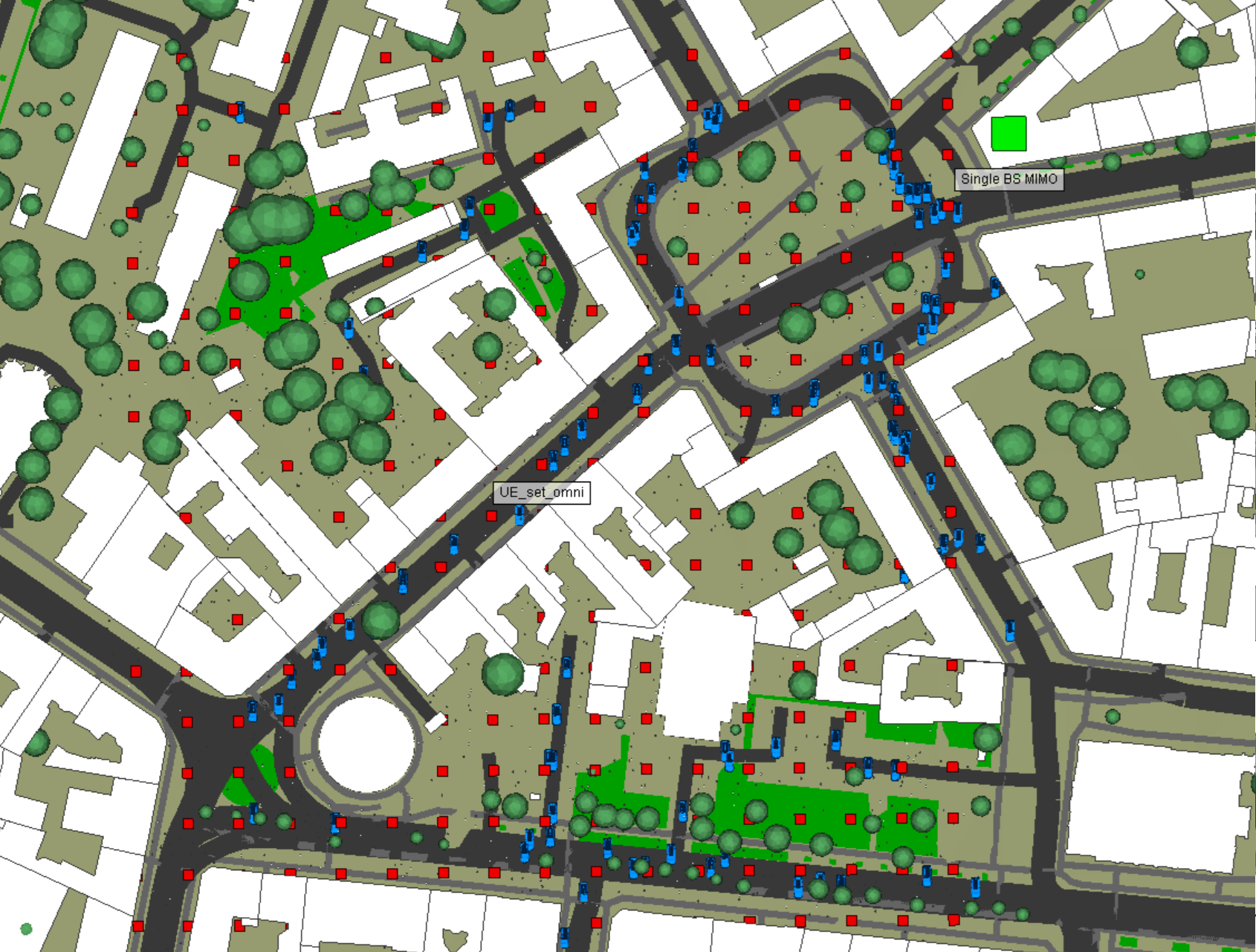}
    \caption{Top view with TX/RX}
    \label{fig:map_scenario_2d}
\end{subfigure}

\caption{Map scenario in Wireless InSite.}
\label{fig_map_scenario}

\end{figure}

With properly defined metrics and KPIs, we can evaluate the performance of the proposed RF-DT in a realistic environment and recommend its optimal configuration. For this purpose, we recreate a $360\times360$~m area in the city center of Poznan, which is depicted in Fig.~\ref{fig:map_scenario_2d}. The area was chosen to be as heterogeneous as possible, enabling both LOS and NLOS propagation, buildings of different heights, parks, roads, and city squares. The BS antenna array is mounted 3~m above the rooftop of a building (green square at Fig.~\ref{fig:map_scenario_2d} and Fig.~\ref{fig_map_scenario_3d}), 20 m above the ground. It is a \textit{uniform planar array} (UPA) comprising half-wavelength dipole elements distanced by half wavelength with two orthogonal linear polarizations ($K=32$), arranged in 4 vertical rows and 4 horizontal columns,  as defined for the reference system in~\cite{3gpp38901}. 
The carrier frequency is 3.5 GHz, with wideband channel sounding performed at $N_{\mathrm{RB}}=100$ equally spaced frequencies over the bandwidth of 100 MHz.
In the evaluated area, UEs are equally spaced on a square grid of size equal to 15~m, creating a total of 306 wireless channel observation points. It is assumed that RX positions are located exclusively outside buildings. Grid points falling inside any building were discarded. Each RX is equipped with an omnidirectional antenna with vertical polarization, positioned at a height of 1.5~m above ground level as suggested in the reference 3GPP configuration~\cite{3gpp38901}. The grid-based RX placement is used in this study to ensure uniform spatial sampling and direct comparability across 3D-RT configurations. The SUMO-based trajectory functionality described in Sec. II is part of the general framework but is not required for the fidelity-runtime analysis presented here.
All results are compared against a reference 3D-RT configuration (Table~\ref{tab:simulation_parameters}), the most computationally demanding one considered, with a 100~m simulation boundary margin added on each side (effectively a $560 \times 560$~m area). It should therefore be interpreted as a high-fidelity benchmark rather than an exact representation of the physical channel. The WIS version used to generate these results is 3.4.4. The 100 vehicles and 1000 human models represent a dense city-center scenario. Vehicles were placed on road areas, whereas human models were restricted to pedestrian-accessible regions. The same object locations were retained across the compared 3D-RT configurations to ensure that the observed differences result exclusively from the evaluated configuration parameters. 
Throughout this section, we will use the following description in the plots' legends: reflections (R), diffractions (D), Diffuse Scattering (DS), humans (h), trees (t), vehicles (v).

\begin{table}[h!]
\centering
\caption{Simulation Parameters}
\label{tab:simulation_parameters}
\begin{tabular}{|p{2.0cm}|p{6cm}|}
\hline
\textbf{Parameter} & \textbf{Value} \\ \hline
Simulation Area & 360 m $\times$ 360 m (52.4098N,16.924E)  \\ \hline
BS Antenna & 4$\times$4, dual linear polarization~\cite{3gpp38901} \\ \hline
Frequency & 3.5 GHz, $N_{\mathrm{RB}}=100$ points over 100 MHz bandwidth \\ \hline
Number of RX & 306 (omnidirectional antenna ~\cite{3gpp38901}), height 1.5 m) \\ \hline
Reference 3D-RT configuration & 20 reflections (R), 2 diffractions (D), Diffuse Scattering (DS): ON (Directive, 2 reflections, 1 diffraction), humans (h): ON (1000), trees (t): ON, vehicles (v): ON (100), simulation boundary margin: 100 m  \\ \hline
\end{tabular}
\end{table}


\subsection{Main parameters comparison}
\begin{figure}[!t]
\centering
\includegraphics[trim={0cm 0cm 0cm 0cm}, clip,width=0.45\textwidth]{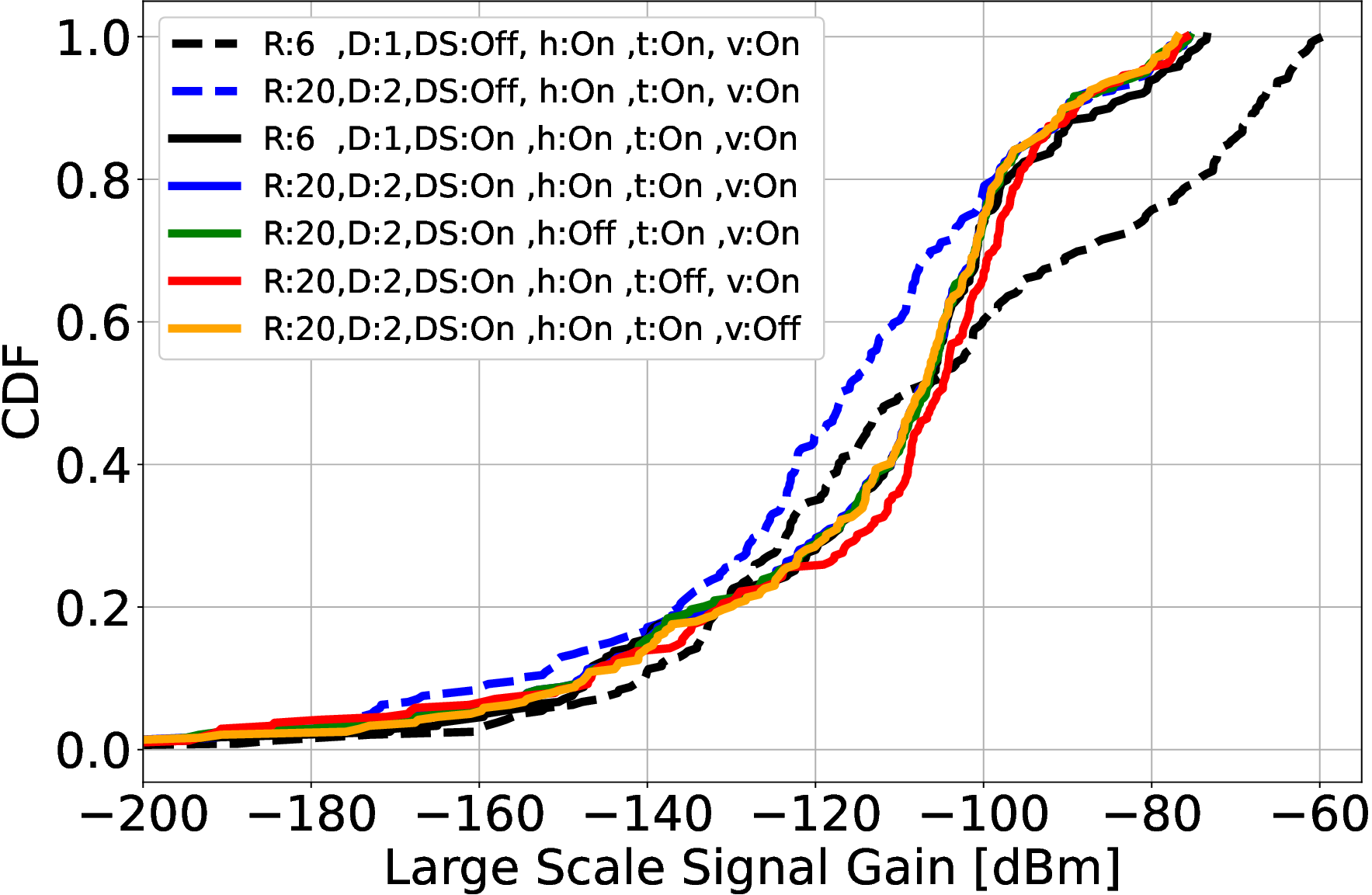}
\caption{CDF of Large Scale Signal Gain}
\label{final_lssg}
\end{figure}

With this setup, we conducted a series of experiments comparing different 3D-RT configurations in terms of metrics defined in Sec.~\ref{sec:Metrics} and computation time. We start with state-of-the-art ones, and then discuss the MMIMO-specific. First, Fig.~\ref{final_lssg} presents the Cumulative Distribution Function (CDF) of LSSG~\eqref{eq:lssg} values at all 306 RX locations for various 3D-RT configurations, with abbreviations defined in Table~\ref{tab:simulation_parameters}.
The reference 3D-RT configuration is shown as a solid blue line. For roughly 25\% of the best RX locations, differences remain within 1~dB due to clear LOS conditions and negligible multipath contributions. In contrast, for the other 75\% of locations, there are significant differences between some 3D-RT configurations. First, disabling the DS effect leads to a decrease in the signal gain of up to 10 dB of 90th-percentile error. That is in line with~\cite{antonescu2019diffuse}, which shows that DS is important for reliable path loss and delay spread estimation.
However, even when DS is active, there are moderate LSSG differences between configurations. Only 6 reflections and 1 diffraction (black line) diverge from the reference scenario, mostly for low LSSG. Exclusion of the tree models (R:20,D:2,DS:On ,h:On,t:Off,v:On) results in a 90th-percentile LSSG error of 4.33~dB. In contrast, omission of human and vehicle modeling leads to a 90th-percentile LSSG error of 1.63~dB. This indicates that the tree models play a dominant role in enhancing the LSSG accuracy, and in some scenarios, humans and vehicles do not have to be simulated.

\begin{figure}[!t] 
\centering
\includegraphics[trim={0cm 0cm 0cm 0cm}, clip,width=0.45\textwidth]{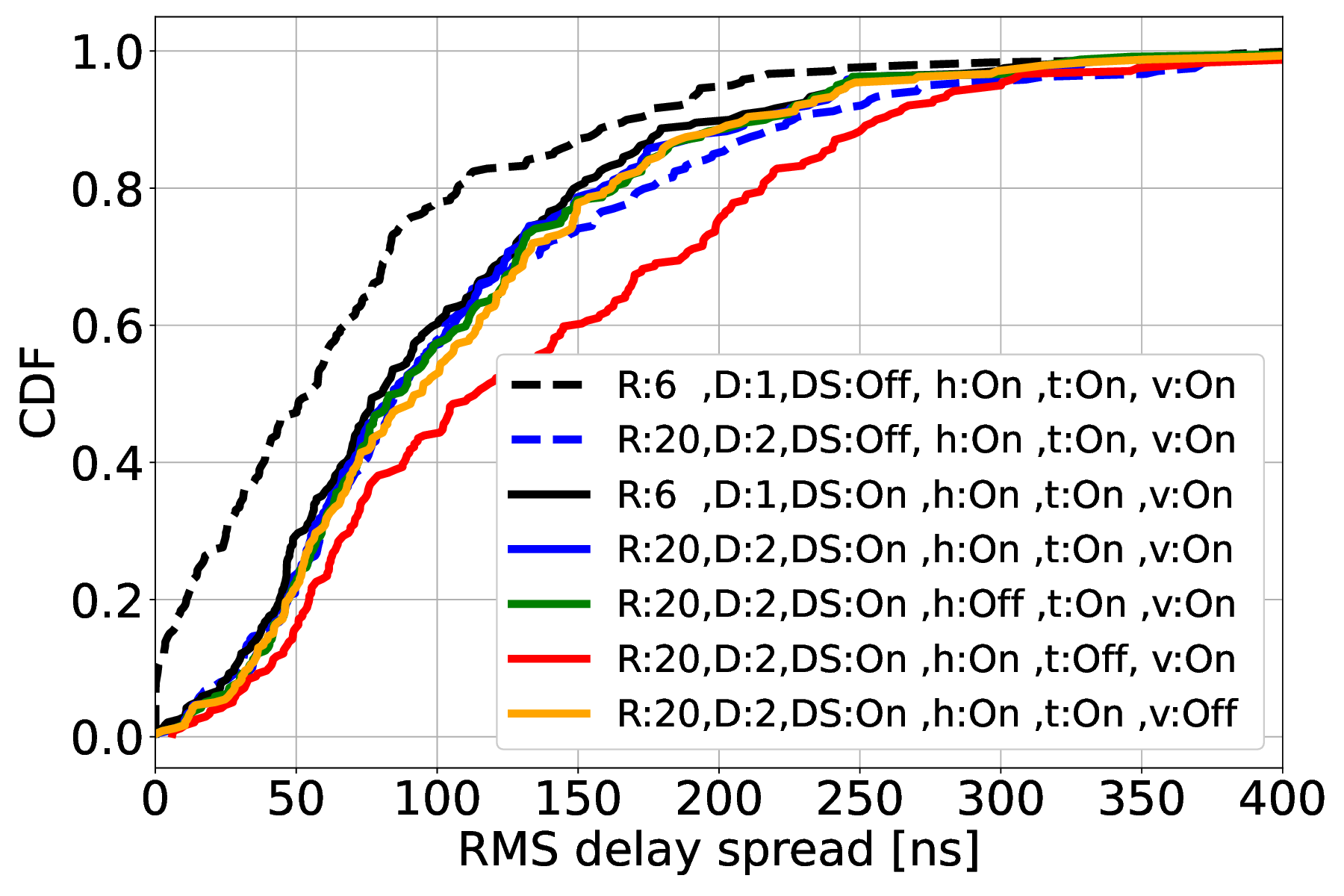}
\caption{CDF of RMS-Delay Spread}
\label{rms_final}
\end{figure}

After having an overview of LSSG, we move to Fig.~\ref{rms_final}, which presents the CDF of RMS-DS~\eqref{RMS-DS} over all UEs and antennas. The scenarios without the DS and the one without tree models yield the highest RMS-DS values, up to 160~ns, significantly higher than in the reference configuration. On the other hand, too low a number of allowed reflections with the DS ON (R:6 ,D:1,DS:On ,h:On ,t:On ,v:On) results in underestimation of the RMS-DS, up to 30~ns. 
Similarly to LSSG analysis, the existence of cars/humans has a negligible impact on this metric distribution.

\begin{figure}[!t]
\centering
\includegraphics[trim={0cm 0cm 0cm 0cm}, clip,width=0.45\textwidth]{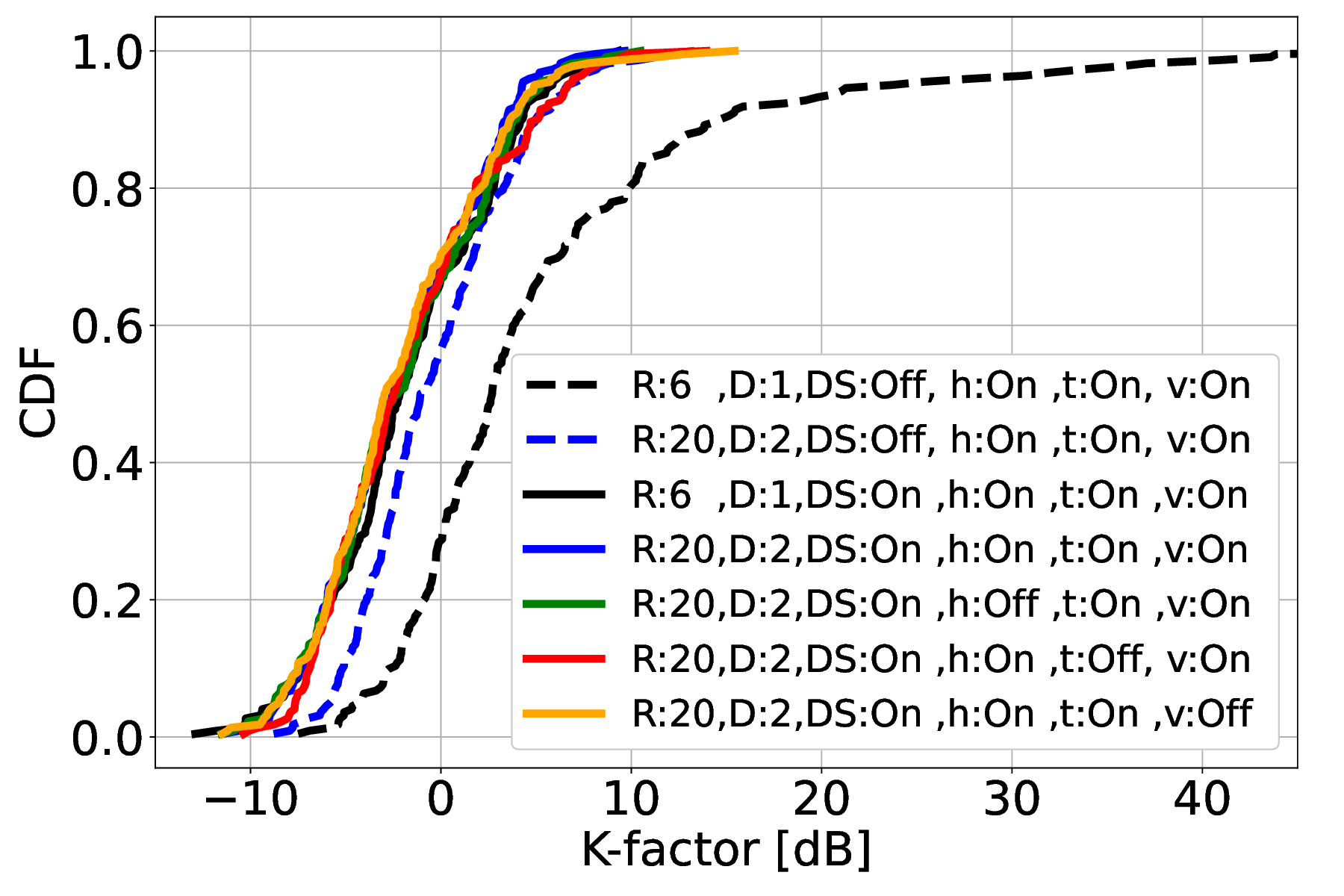}
\caption{CDF of Rician $\mathcal{K}$-factor}
\label{k_final}
\end{figure}

Additional insights into the radio channel characteristics can be provided by studying the CDF of Rician $\mathcal{K}$-factor~\eqref{rician_k_factor} over all UEs and antennas, as shown in Fig.~\ref{k_final}. Recall that while in an ideal Rayleigh channel $-\infty$ dB is expected, for the LOS $\mathcal{K}\to \infty$ dB. The reference solution has most of its samples around 0 dB, meaning that while half of the received power is conveyed by a single path, the other half reaches the RX over other paths. As expected, an increasing number of interactions with the environment, mostly by enabling the DS, results in a greater contribution of NLOS components, i.e., lower $\mathcal{K}$ values. Most interestingly, for this metric, there are negligible differences between results as long as the DS is ON, e.g., the number of reflections and diffractions can be reduced, or the trees do not have to be modeled, still achieving high $\mathcal{K}$-factor estimation accuracy. 

\begin{figure}[!t]
\centering
\includegraphics[trim={0cm 0cm 0cm 0cm}, clip,width=0.45\textwidth]{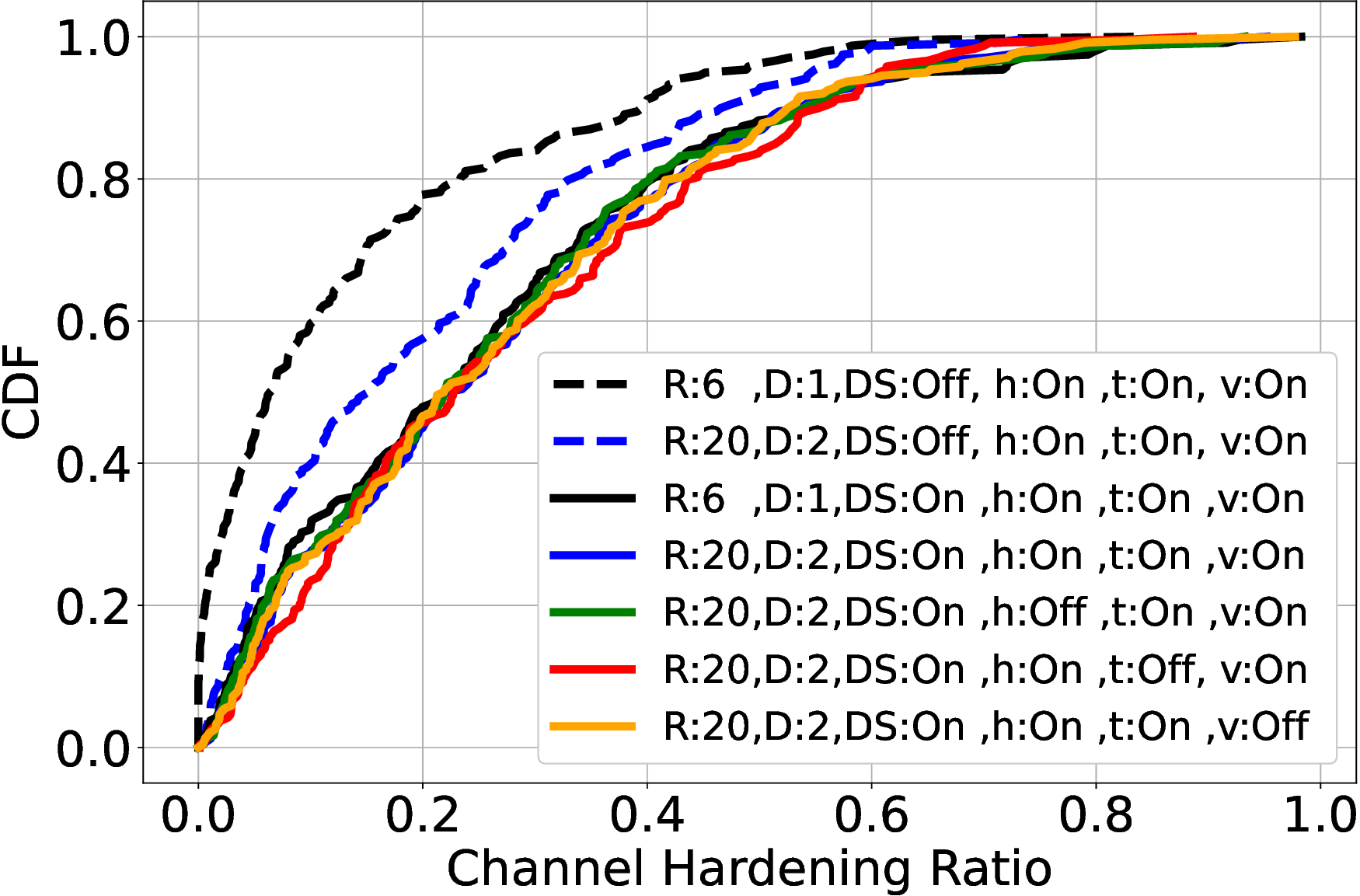}
\caption{CDF of Channel Hardening Ratio}
\label{chr_final}
\end{figure}

\begin{figure}[!t]
\centering
\includegraphics[trim={0cm 0cm 0cm 0cm}, clip,width=0.45\textwidth]{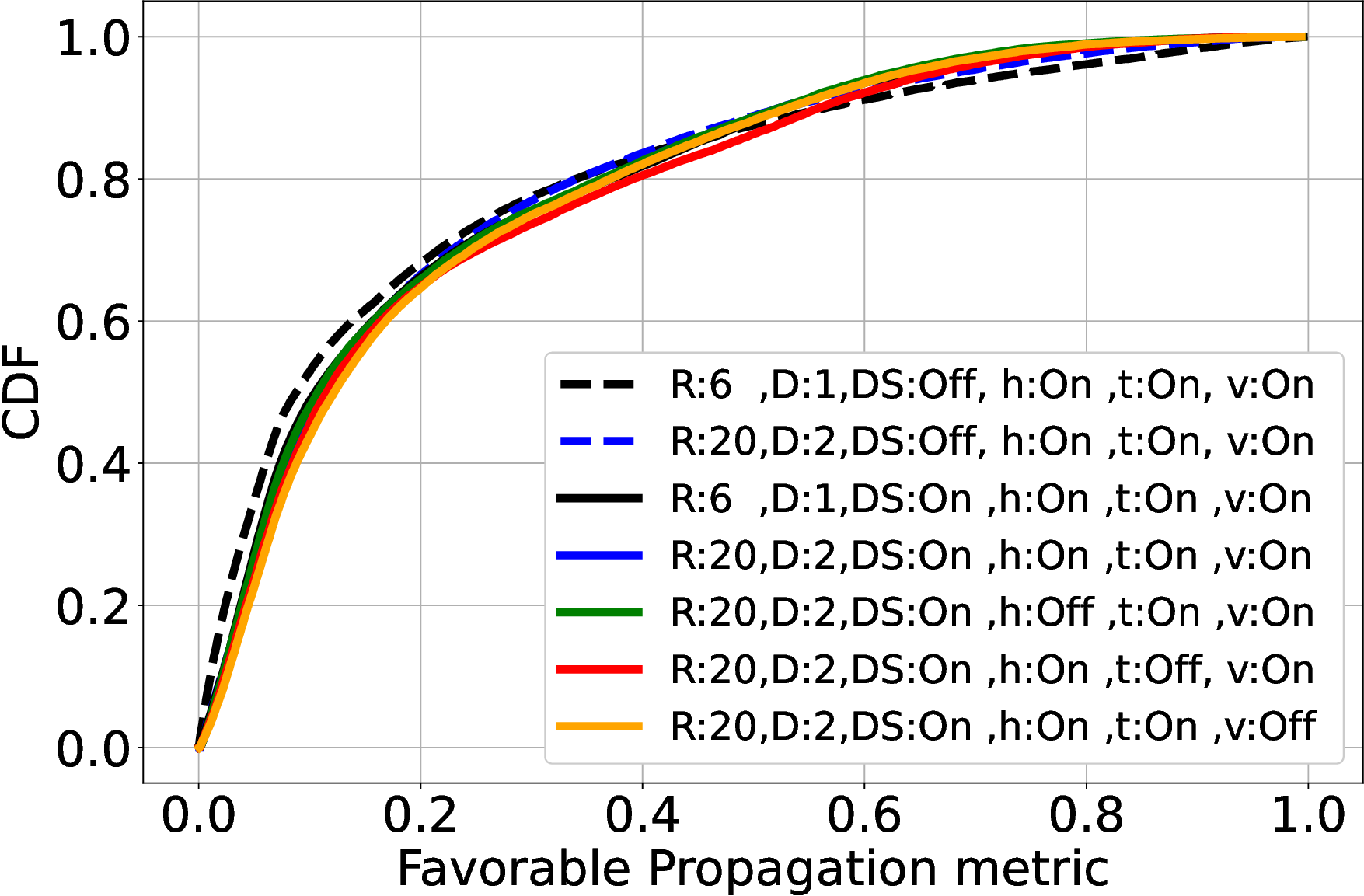}
\caption{CDF of Favorable Propagation}
\label{fig:fp_final}
\end{figure}

Next, we move to the MMIMO-specific metrics. In Fig.~\ref{chr_final}, the impact of various simulation parameters on the CHR~\eqref{eq:chr} is shown. Recall that while in the Rayleigh channel $1/K\approx0.03$ is expected, there should be 0 for the pure LOS channel. In around 90\% of locations, the channel variance is stronger than expected for the Rayleigh channel, meaning that the channel hardening effect is not very strong. This supports the idea of using 3D-RT-based DT for MMIMO investigation in practical scenarios. While all the DS-enabled configurations follow a similar trajectory, omitting these effects results in a significant channel hardening ratio error.
Another important MMIMO effect is FP, presented in~\eqref{eq:fp}, whose metric's CDF over all possible pairs of UEs is shown in Fig.~\ref{fig:fp_final}. Most interestingly, nearly all 3D-RT configurations result in similar metric distributions. Slightly divergent is only configuration with 6 reflections and DS inactive. Most interestingly, there are nearly no UEs with a fully orthogonal channel ($FP_{u_1,u_2}=0$), but only around 10\% have FP metric greater than 0.5, i.e., around 10\% UEs will have interference power from the other co-allocated UE higher than 50\% of its wanted signal when the Maximal Ratio Transmission scheme is used. 

\begin{figure}[!t]
\centering
\includegraphics[trim={0cm 0cm 0cm 0cm}, clip,width=0.45\textwidth]{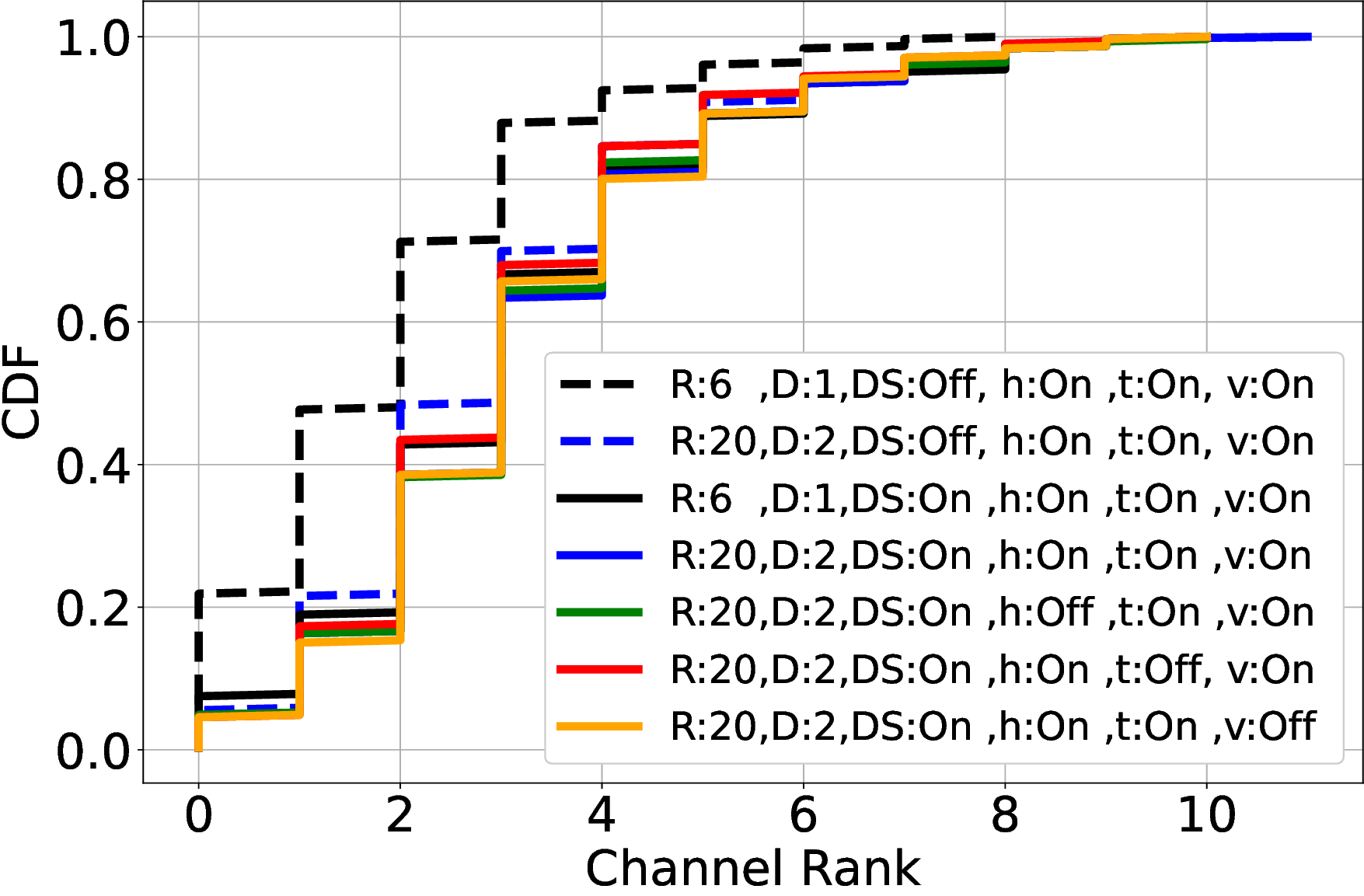}
\caption{CDF of the Rank of the channel spatial correlation matrix}
\label{final_rank}
\end{figure}

Finally, the CDF of the rank of the channel spatial correlation matrix over multiple users is presented in Fig.~\ref{final_rank}. While in the ideal Rayleigh channel, one should observe a value of 32, the simulations revealed much smaller values. The simple case (6 reflections, 1 diffraction, and DS Off) has the lowest channel rank for every percentile. Enabling DS results in improving Channel Rank by 1 or 2 in most of the RXs, regardless of the number of interactions included. Still, the median value of 3 is much lower than expected from the Rayleigh channel. 

\subsection{Diffuse Scattering Configuration}
The above results show that DS significantly impacts most of the tested KPIs. Moreover, its impact is expected to grow in future systems due to shorter wavelengths, as even minor surface irregularities cause significant scattering~\cite{rappaport2013millimeter}. Thus, we evaluate the impact of DS modeling parameters and recommend a configuration.

\begin{figure}[!t]
\centering

\begin{subfigure}[b]{0.49\columnwidth}
    \centering
    \includegraphics[trim={0cm 0cm 0cm 0cm}, clip, width=\linewidth]{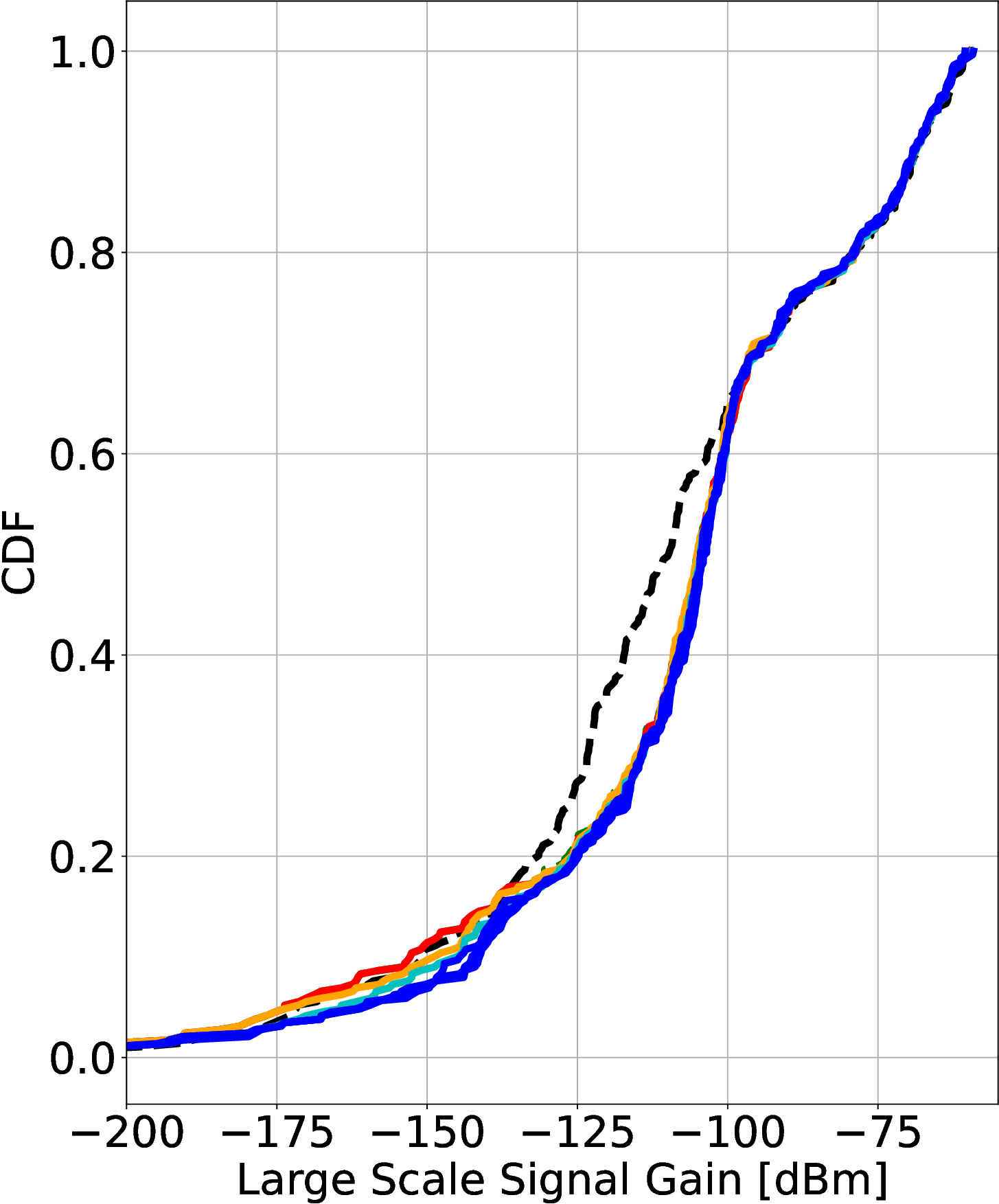}
    \caption{Large Scale Signal Gain}
    \label{ds_params_rss}
\end{subfigure}
\hfill
\begin{subfigure}[b]{0.49\columnwidth}
    \centering
    \includegraphics[trim={0cm 0cm 0cm 0cm}, clip, width=\linewidth]{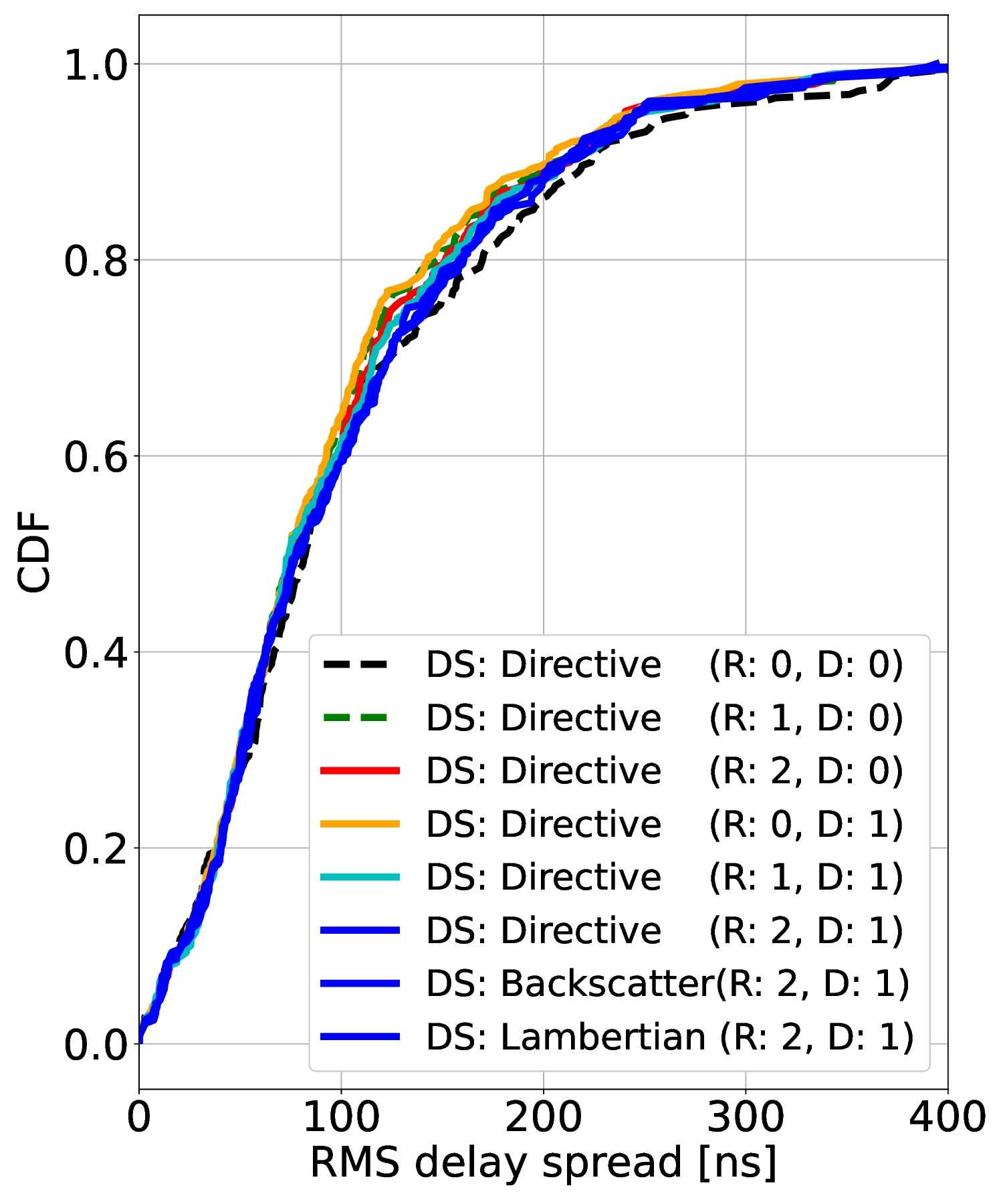}
    \caption{RMS Delay Spread}
    \label{ds_params_rms}
\end{subfigure}

\caption{Comparison of DS models and maximal number of reflections (R) and diffractions (D). Other parameters as in Table~\ref{tab:simulation_parameters}.}
\label{fig:ds_combined}

\end{figure}

The CDF of LSSG is presented in Fig.~\ref{ds_params_rss}. First, it is evident from the comparison of the blue series that there is a negligible effect of changing the DS model on the results. 
Next, it is visible that the scattered ray needs at least one diffraction or reflection to reach the receiver, i.e., a configuration with only LOS propagation possible ($R=0, D=0$) shows significant error for low LSSG values. The other DS configurations are nearly equivalent from the LSSG distribution perspective.

Next, Fig.~\ref{ds_params_rms} presents the CDF of RMS-DS for the same DS configurations as above. Again, there is a negligible difference between DS models. On the other hand, there is a much larger impact from the maximal number of diffractions or reflections of the scattered rays. There should be at least 1 diffraction and 1 reflection allowed per scattered ray to observe negligible errors with respect to the reference scenario.    

\subsection{Simulation boundary margin}
\begin{figure}[!t]
\centering

\begin{subfigure}[b]{0.48\columnwidth}
    \centering
    \includegraphics[trim={0cm 0cm 0cm 0cm}, clip, width=\linewidth]{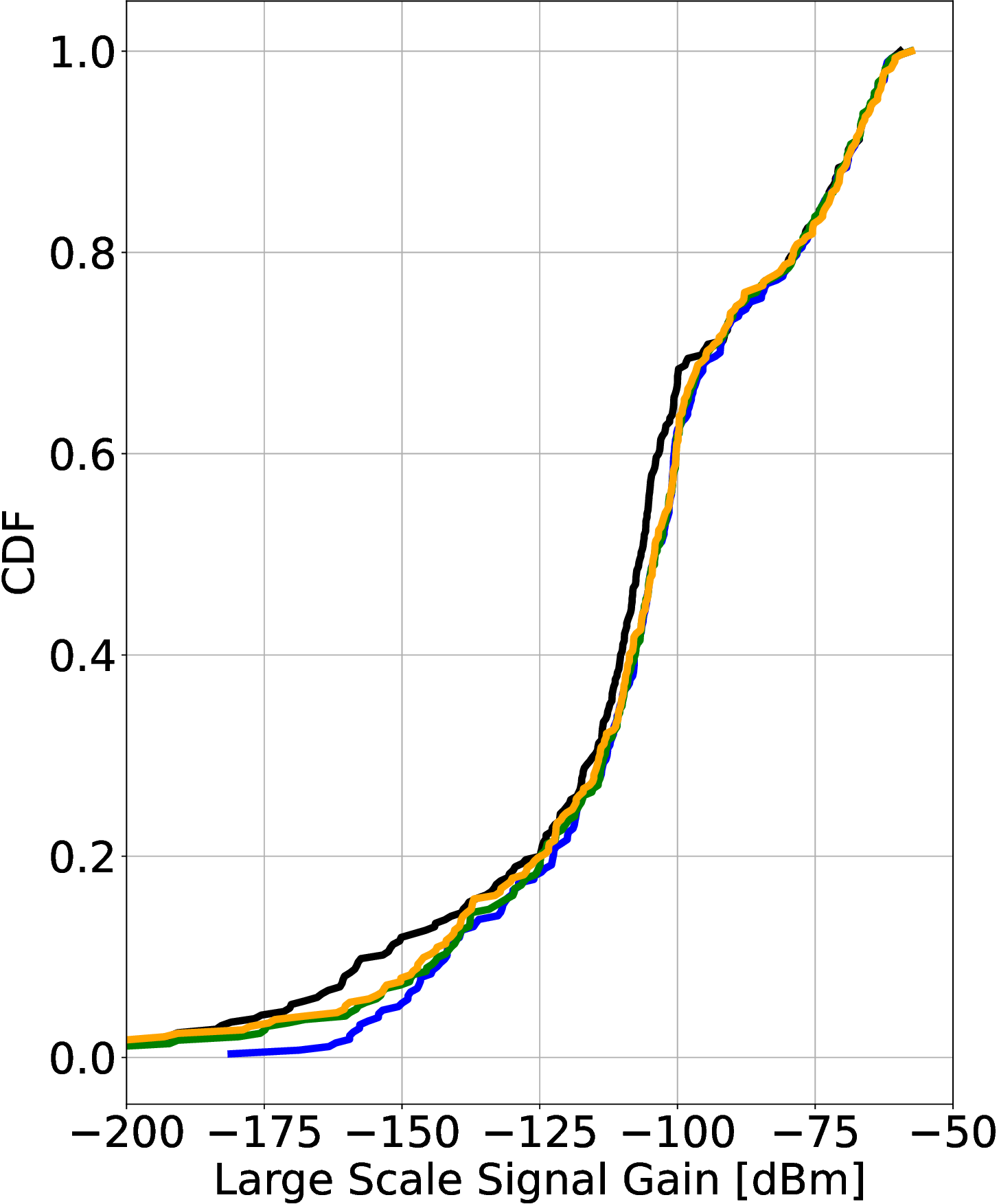}
    \caption{Large Scale Signal Gain}
    \label{fig:lssg_border}
\end{subfigure}
\hfill
\begin{subfigure}[b]{0.48\columnwidth}
    \centering
    \includegraphics[trim={0cm 0cm 0cm 0cm}, clip, width=\linewidth]{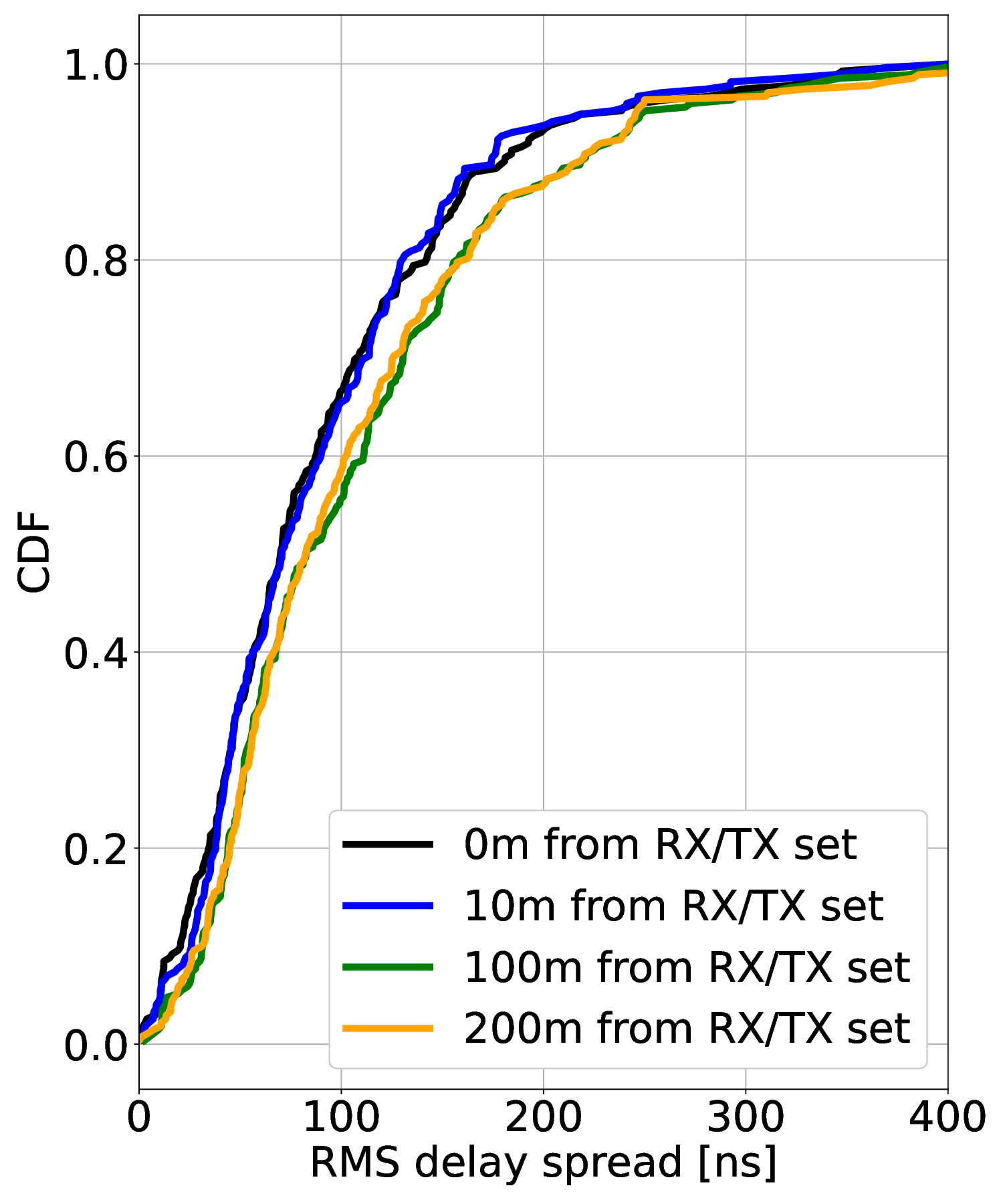}
    \caption{RMS Delay Spread}
    \label{fig:area_rms}
\end{subfigure}

\caption{Impact of simulation boundary margins on Large Scale Signal Gain and RMS Delay Spread. Other parameters as in Table~\ref{tab:simulation_parameters}.}
\label{fig:border_combined}

\end{figure}

When running 3D-RT simulations, the signal between the TX and RX propagates along multiple paths, potentially interacting with objects far from the shortest Euclidean path. Therefore, it is necessary to define a boundary margin around the area within the TX and RX positions. Rays reaching this boundary are excluded from further propagation. The boundary margin is thus a key parameter that balances 3D-RT computational complexity and modeling accuracy. 
Four boundary margin values were considered: 0~m, 10~m, 100~m, and 200~m. The corresponding CDFs of LSSG and RMS DS are presented in Fig.~\ref{fig:lssg_border} and Fig.~\ref{fig:area_rms}, respectively. Other metrics are omitted, as they do not provide additional insights. As shown in Fig.~\ref{fig:lssg_border}, smaller boundary margins lead to significantly higher LSSG errors. In particular, for a boundary margin of 0~m, the 90th percentile error reaches 7.43~dB (with a median of 3.49~dB), while increasing the boundary margin to 10~m reduces the 90th percentile error to 6.79~dB (median 1.80~dB). A further increase to 100~m results in a substantial improvement, with the 90th percentile error dropping to 2.36~dB (median 0.47~dB). This indicates that boundary margins of 100~m and above provide similar and significantly improved LSSG distributions compared to smaller values.

The lack of additional faraway reflections and diffractions has a noticeable impact on the RMS-DS distribution. As shown in Fig.~\ref{fig:area_rms}, increasing the boundary margin leads to higher RMS-DS values, as longer-delay propagation paths are progressively captured. 

For a boundary margin of 0~m, the RMS-DS is significantly underestimated (median 18.30~ns, 90th percentile 114.79~ns), while increasing the boundary margin to 10~m provides only a moderate improvement (median 12.70~ns, 90th percentile 88.75~ns). In contrast, a boundary margin of 100~m results in a substantial reduction of the discrepancy (median 4.58~ns, 90th percentile 30.08~ns). Further increasing the boundary margin to 200~m yields negligible additional changes, indicating convergence of the RMS-DS statistics. Considering it together with the results in Fig.~\ref{fig:lssg_border} suggests a 100 m simulation boundary margin is a reasonable choice.





\subsection{Movable objects: impact of humans and cars}
The real world consists of a wide variety of objects, some of which are movable, like vehicles or humans. The question is whether typical movable objects can impact the channel propagation significantly, requiring it to be recalculated based on the object's current location, i.e., when cars or persons move. There is also a hypothesis that the impact can be visible only when the movable object density is high enough. On the one hand such objects can obstruct some paths, leading to slightly lower received power or reduced multipath effects. On the other hand, the reflection or diffraction of these objects can increase channel richness in some areas.

The simulations have been performed with different densities of vehicles and humans in the simulation area, with each object placed randomly. The data in~\cite{ostermeijer2022automobiles} allows us to calculate the car density in Beijing to be 980 Vehicles per $km^2$ (V/$km^2$). While this varies among cities and their regions, two values were tested: 700 V/$km^2$ and 1400 V/$km^2$. As for the population density~\cite{ostermeijer2022automobiles} shows the median (over multiple cities) of 5.6k humans per $km^2$ (H/$km^2$) and a maximum of 34 k H/$km^2$. While only around 10\% of the population is at a given moment outside two representative values were used: 700 H/$km^2$ and 7000 H/$km^2$. 

\begin{figure}[!t]
\centering

\begin{subfigure}[b]{0.49\columnwidth}
    \centering
    \includegraphics[trim={0cm 0cm 0cm 0cm}, clip, width=\linewidth]{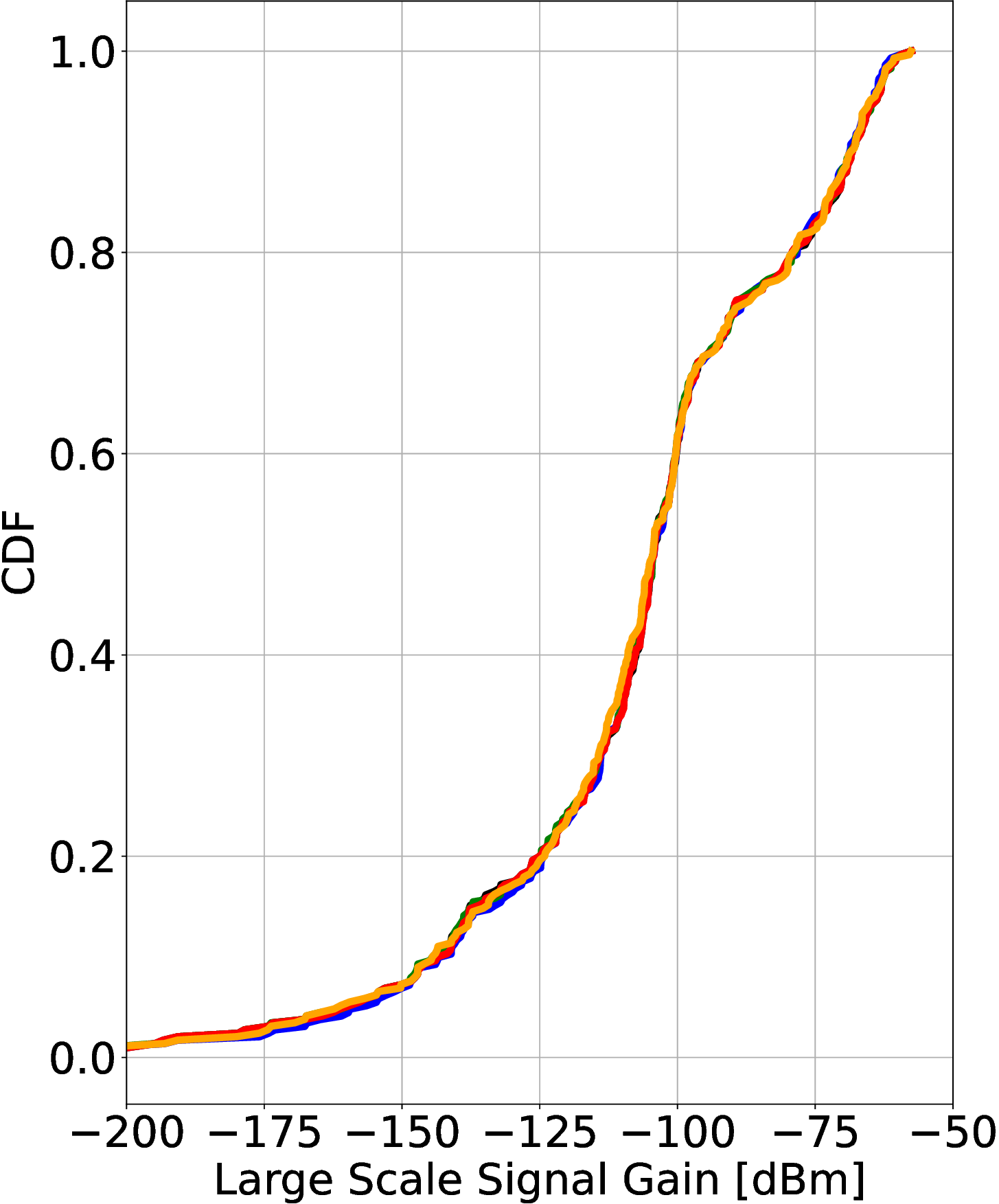}
    \caption{Large Scale Signal Gain}
    \label{fig:humans_lssg}
\end{subfigure}
\hfill
\begin{subfigure}[b]{0.49\columnwidth}
    \centering
    \includegraphics[trim={0cm 0cm 0cm 0cm}, clip, width=\linewidth]{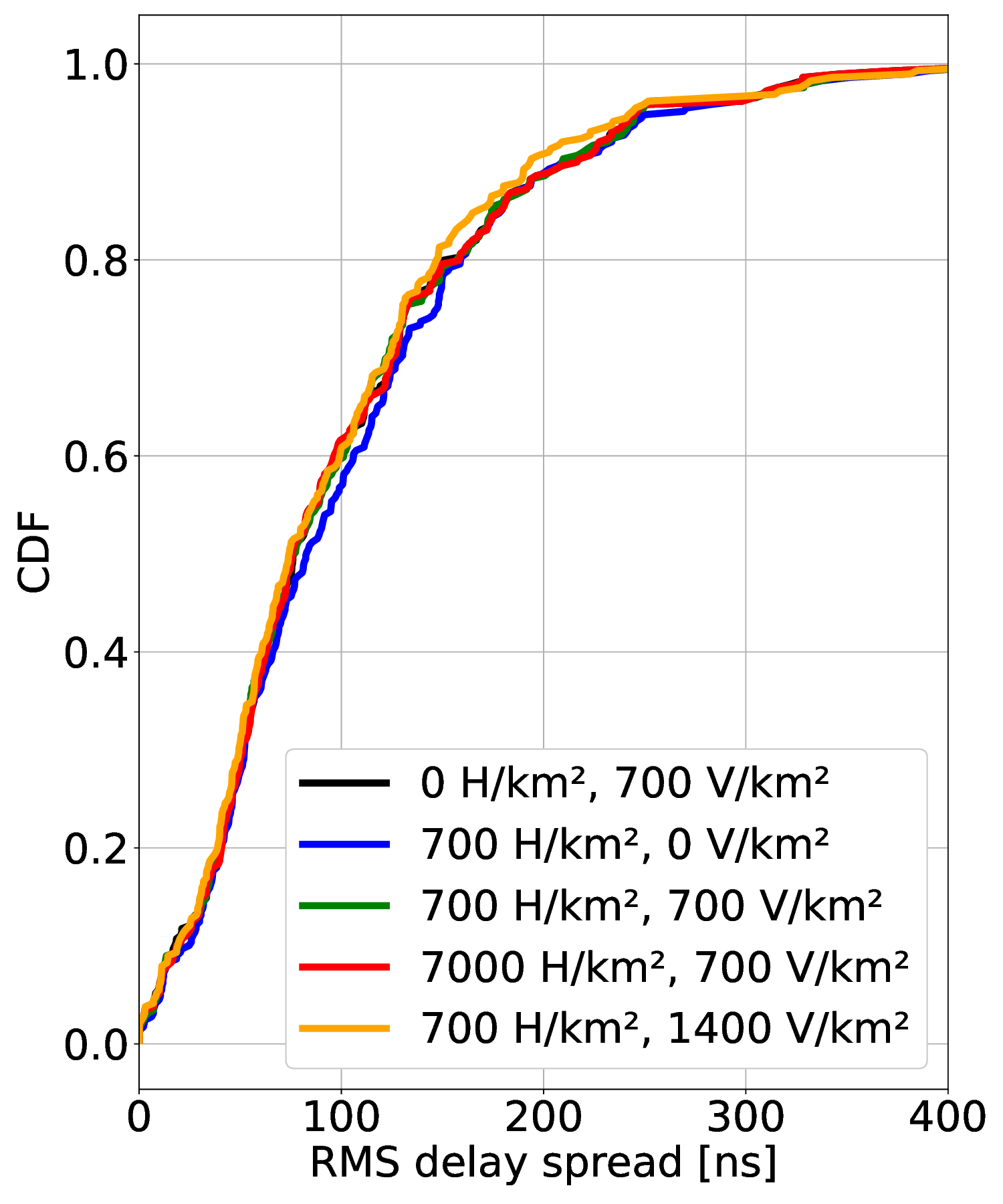}
    \caption{RMS Delay Spread}
    \label{fig:humans_rms}
\end{subfigure}

\caption{Comparison of Large Scale Signal Gain and RMS Delay Spread for various human and vehicle densities. Other parameters as in Table~\ref{tab:simulation_parameters}.}
\label{fig:humans_combined}

\end{figure}

Fig.~\ref{fig:humans_lssg} presents CDFs of LSSG for varying densities of movable objects. In general, there is no significant impact of vehicles or humans on the metric distribution. The maximum differences are up to 3 dB, a value showing there is an impact of these objects on the channel calculated, but more from the small-scale channel properties perspective.
Similar conclusions can be drawn when observing the distribution of RMS Delay Spread in Fig.~\ref{fig:humans_rms}. There are no significant distribution changes after adding movable objects. The median RMS-DS decreased by only about 10 ns after deployment of 700 humans and 1400 vehicles per $km^2$, probably as a result of blockage of some rays by human bodies or vehicles.

The above results show that the large scale channel properties can be reliably assessed without movable objects modeling. On the other hand, movable objects can be an essential tool to provide channel variability in time, if multiple channel datasets of a given area are to be provided varying in small scale effects. 
Although 3D-RT simulations are inherently deterministic, randomness can be introduced by randomly assigning or predefining the positions of humans/vehicles.



\subsection{RT configuration recommendations}
Based on the performed simulations, the following recommendations can be formulated for the configuration of the RF-DT:
\begin{itemize}
    \item use the maximum of 20 reflections and 2 diffractions for standard rays (as will be shown in the next section, these numbers do not have main impact on the computational complexity thus allowing to use a bit higher values);
    \item use tree models;
    \item use any Diffuse Scattering model allowing for a maximum of 1 reflection and 1 diffraction after scattering; 
    \item use simulation boundary margin of 100 m;
    \item omit vehicles and human modeling if only large scale metrics are needed, though these can be used to introduce time changes of small scale fading.
\end{itemize}

\section{3D-RT Configuration Selection Under Runtime Constraints }
\label{sec:real_time_DT}
As discussed above, in general, increasing the simulation complexity, e.g., enabling the DS effect, improves the accuracy of the radio channel (with some exceptions, such as modeling human models, which has only a minor impact on results). However, the key challenge here is to find a balance by selecting an appropriate RF-DT configuration, taking into account the different times needed for running the 3D-RT simulation, and the fidelity of the results. 
In~\cite{salehi2024multiverse}, the authors point out that the available time for the DT response depends on the application. It is suggested to use a fixed value, e.g., a lower one, for critical safety communications between vehicles. However, the question is how we should calculate the time budget. 

One potential application of RF-DT is online network optimization, where the DT tests various network configurations. The key issue here may be the evolution of the real-world channel in time; e.g., due to UE (RX) movement, the channel can change before the RF-DT completes its computations. As a result, the RF-DT optimizes the network based on an outdated channel realization.
\subsection{Methodology}
\label{sec_methodology}
We assume that $h_{n,k,u}(t)$ represents the ideal channel at a given timestamp $t$, while $h_{n,k,u}^{\mathrm{(DT)}}(t)$ denotes the channel calculated by RF-DT, using 3D-RT, for the same timestamp (meaning: environment state as at time $t$). Observe that this is a slight extension of the notation used in (\ref{eq3}). However, due to the computation time $\tau$ required by 3D-RT, the actual channel in the real world changes during that time. As a result, the true channel is no longer $h_{n,k,u}(t)$, but ${h}_{n,k,u}(t+\tau)$.

Therefore, the error between the actual channel and the DT calculation can be defined as
\begin{align}
{h}_{n,k,u}(t+\tau) - h_{n,k,u}^{\mathrm{(DT)}}(t) =&\underbrace{{h}_{n,k,u}(t+\tau)-h_{n,k,u}(t)}_{e^{\mathrm{(time)}}_{n,k,u}(\tau)}
\nonumber \\  
+ &\underbrace{{h}_{n,k,u}(t)-h_{n,k,u}^{\mathrm{(DT)}}(t)}_{e^{\mathrm{(DT)}}_{n,k,u}},
\label{eq_DT_error_model}
\end{align}
where $e^{\mathrm{(time)}}_{n,k,u}(\tau)$ is the error caused by the changes in channel in time and $e^{\mathrm{(DT)}}_{n,k,u}$ is the error caused by the inaccurate DT calculation. Let $h^{(\mathrm{DT})}_{n,k,u}(t)$ denote the output of RF-DT that becomes available at time $t+\tau$, computed from the scene snapshot at time $t$. We can define a Normalized Mean Squared Error (NMSE) for $u$-th user channel for 3D-RT calculations lasting time $\tau$ as
\begin{subequations}
  \begin{align}
NMSE_u\!\!\!&=\!\!\frac{\mathbb{E}_{n,k}\!\left[\,|{h}_{n,k,u}(t+\tau) - h_{n,k,u}^{\mathrm{(DT)}}(t)|^2\,\right]}{
2\mathbb{E}_{n,k}\!\left[\,|{h}_{n,k,u}(t)|^2\,\right]
}
\label{eq_NMSE1}
\\ &
=\!\!\underbrace{\frac{\mathbb{E}_{n,k}\!\left[\,|e^{\mathrm{(time)}}_{n,k,u}(\tau)|^2\,\right]}{
2\mathbb{E}_{n,k}\!\left[\,|{h}_{n,k,u}(t)|^2\,\right]}}_{NMSE_u^{\mathrm{(time)}}}
\!+\!
\underbrace{\frac{\mathbb{E}_{n,k}\!\left[\,|e^{\mathrm{(DT)}}_{n,k,u}|^2\,\right]}{
2\mathbb{E}_{n,k}\!\left[\,|{h}_{n,k,u}(t)|^2\,\right]}}_{NMSE_u^{\mathrm{(DT)}}},
\label{eq_NMSE2}
\end{align}  
\end{subequations}
where $\mathbb{E}_{n,k}[~]$ denotes the expectation operator obtained by averaging over all resource blocks and antennas. Observe that (\ref{eq_NMSE2}) was obtained from (\ref{eq_NMSE1}) by assuming that error over channel changes and DT accuracy are uncorrelated, i.e., 
\begin{equation}
\mathbb{E}\!\left[e^{\mathrm{(time)}}_{n,k,u}(\tau) \left(e^{\mathrm{(DT)}}_{n,k,u}\right)^{*}\right] = 0,
\end{equation}
justified by the different (numerical vs. environmental) nature of these errors.
Most importantly, the above result in (\ref{eq_NMSE2}) shows that the power of both normalized errors can be simply added. The normalization is important in order to consider similarly errors observed by users close and far away from the BS while averaging, i.e.,
\begin{equation}
    \overline{NMSE}\!\!=\!\mathbb{E}_{u}\!\! \left[\! NMSE^{\mathrm{(time)}}_{u}\!\right]\!+\!\mathbb{E}_{u}\!\! \left[\! NMSE^{\mathrm{(DT)}}_{u}\!\right].
    \label{eq_total_NMSE}
\end{equation}
It is suggested to select such a DT configuration that minimizes the total NMSE, i.e.,
\begin{equation}
    \min \overline{NMSE}.
    \label{eq_NMSE_optimal}
\end{equation}

The $NMSE_u^{\mathrm{(DT)}}$ represents the error resulting from physical simplifications in the 3D-RT (e.g., the number of reflections, diffractions, or the use of DS). While the exact channel $h_{n,k,u}(t)$ is not available at the 3D-RT, we can assume that the ground truth can be estimated by the result of 3D-RT with the most complex configuration, in our case, based on the parameters in Tab.~\ref{tab:simulation_parameters}.  
For each DT configuration, we can calculate different $\mathbb{E}_{u}\!\! \left[\! NMSE^{\mathrm{(DT)}}_{u}\!\right]$ value.

The $NMSE_u^{\mathrm{(time)}}$ describes the channel information degradation over time $\tau$ caused by the mobility of the UEs and the changes in the radio propagation environment. There are various options for modeling this error. 

First option would be to utilize the grid of channel estimates in different locations returned by the 3D-RT, i.e., assume that if UE travels at speed $v$ after time $T$ it reaches adjacent location for which 3D-RT results are available and $NMSE_u^{\mathrm{(time)}}$ can be calculated. The accuracy of this approach relies on the density of the RX locations simulated. As an example, if UE moves at 3.6 km/h and the RX points spacing is 1 m the resolution of $NMSE_u^{\mathrm{(time)}}$ is 1 s.  

If we assume that between ${h}_{n,k,u}(t+\tau)$ and $h_{n,k,u}(t)$ the user moved by maximum of a few wavelengths, i.e., there is only change in small fadings effect and the Rayleigh fading model is applicable we obtain that the mean channel gain is fixed, i.e., $\mathbb{E}_{n,k}\left[ \left|{h}_{n,k,u}(t+\tau)\right|^2\right]=\mathbb{E}_{n,k}\left[ \left|{h}_{n,k,u}(t)\right|^2\right]$ and the autocorrelation is defined by Jakes model as
\begin{align}
    R_u(\tau)&=\mathbb{E}_{n,k}\!\!\left[ {h}_{n,k,u}(t){h}^*_{n,k,u}(t\!+\!\tau)\right]\!\!
    \nonumber \\ &
    =\!\!
    \mathbb{E}_{n,k}\!\!\left[\! \left|{h}_{n,k,u}(t)\right|^2\!\right]\!J_0 \! \left(\! 2\pi f^{(\mathrm{D)}}_u \! \tau \!\right),
\end{align}
where $J_0(~)$ denotes 0-th order Bessel function and $f^{(\mathrm{D)}}_u $ denotes $u$-th UE Doppler frequency. These can be used to derive time NMSE by substituting $e^{\mathrm{(time)}}_{n,k,u}(\tau)$ definition as 
\begin{align}
    \frac{\mathbb{E}_{n,k}\!\left[\!|e^{\mathrm{(time)}}_{n,k,u}(\tau)|^2\!\right]}{
2\mathbb{E}_{n,k}\!\left[|{h}_{n,k,u}(t)|^2\right]}\!&=\!\!
\frac{2\mathbb{E}_{n,k}\!\left[\,|{h}_{n,k,u}(t)|^2\!\right]\!\!
-\!\!2R_u(\tau)
}{
2\mathbb{E}_{n,k}\!\left[\,|{h}_{n,k,u}(t)|^2\,\right]}
\nonumber \\ &
=1-J_0 \! \left(\! 2\pi f^{(\mathrm{D)}}_u \! \tau \!\right)
\end{align}
Knowing the shape of $J_0(~)$ around 0 it is known that the NMSE equals 0 for $\tau=0$ and increases to its first maximum equal 1 when $2\pi f^{(\mathrm{D)}}_u \! \tau\approx2.4$, being equivalent to $\tau=0.38/f^{(\mathrm{D)}}_u$. As an example for 3.5 GHz carrier frequency and a UE being pedestrian of speed 3.6 km/h the NMSE reaches maximum after just 33 ms. This shows that under the Rayleigh fading assumption the time budget for the real-time 3D-RT-DT operation is very short. 

However, the error above can be quite pessimistic, as it accounts for complex samples that in practice are rarely needed for system-level DT optimization. In such cases, e.g., for load balancing between cells, it is probably large scale channel gain $|{h}_{n,k,u}(t)|^2$ that is of importance. Most importantly, the derivations in (\ref{eq_DT_error_model})-(\ref{eq_total_NMSE}) can be easily repeated using  $|{h}_{n,k,u}(t)|^2$ instead of ${h}_{n,k,u}(t)$ allowing for a similar error decomposition. 

\begin{table}[tb]
\centering
\caption{All simulation scenarios}
\label{tab:scenario_parameters}
\begin{tabular}{|p{0.9cm}|p{7cm}|}
\cline{1-2}
\textbf{Scenario} & \textbf{Parameters}  \\ \cline{1-2}
\centering S1 & R:0, D:0, DS:Off(R:2, D:1), h:On, t:On, v:On \\
\centering S2 & R:20, D:2, DS:Off(R:2, D:1), h:On, t:On, v:On \\
\centering S3 & R:0, D:0, DS:On(R:2, D:1), h:On, t:On, v:On \\
\centering S4 & R:20, D:2, DS:On(R:2, D:1), h:On, t:On, v:On \\
\centering S5 & R:20, D:2, DS:On(R:1, D:0), h:On, t:On, v:On \\
\centering S6 & R:20, D:2, DS:On(R:2, D:0), h:On, t:On, v:On \\
\centering S7 & R:20, D:2, DS:On(R:0, D:1), h:On, t:On, v:On \\
\centering S8 & R:20, D:2, DS:On(R:1, D:1), h:On, t:On, v:On \\
\centering S9 & R:20, D:2, DS:On, h:Off, t:On, v:On \\
\centering S10 & R:20, D:2, DS:On, h:On, t:Off, v:On \\
\centering S11 & R:20, D:2, DS:On, h:On, t:On, v:Off \\
\centering S12 & R:20, D:2, DS:On(R:2, D:1), h:On, t:On, v:On, border:0m \\
\centering S13 & R:20, D:2, DS:On(R:2, D:1), h:On, t:On, v:On, border:10m \\
\centering S14 & R:20, D:2, DS:On(R:2, D:1), h:On, t:On, v:On, border:100m \\
\centering S15 & R:20, D:2, DS:On(R:2, D:1), h:On, t:On, v:On, border:200m \\
\centering S16 & R:20, D:2, DS:On(Lambertian), h:On, t:On, v:On \\
\centering S17 & R:20, D:2, DS:On(Dir. with Backscatter), h:On, t:On, v:On \\
\cline{1-2}
\end{tabular}
\end{table}

\subsection{Numerical results}
\begin{figure}[!t]
\centering
\includegraphics[trim={4cm 0cm 4cm 0cm}, clip,width=0.45\textwidth]{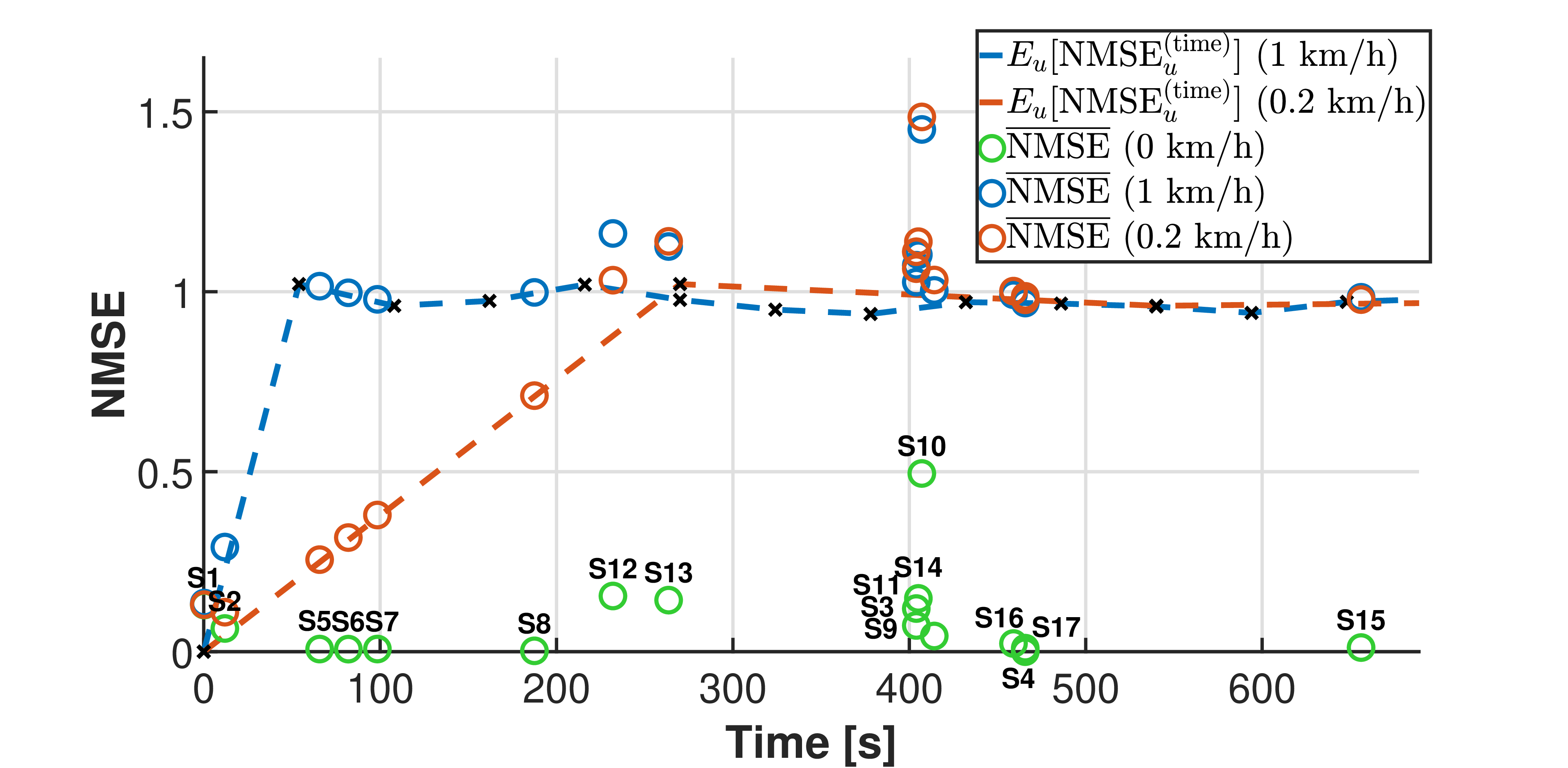}
\caption{NMSE of complex channel coefficients ${h}_{n,k,u}(t)$ for: static scenario ($\mathbb{E}_{u}\!\! \left[\! NMSE^{\mathrm{(time)}}_{u}\!\right]=0$), RX moving with 0.2 km/h and 1 km/h.} 
\label{fig:nmse_final_complex}
\end{figure}

To evaluate the proposed approach, a total of 17 3D-RT configurations were tested, the same as presented in the previous section, with the explanation of each scenario presented in Table~\ref{tab:scenario_parameters}. The DT framework ran on a workstation equipped with an AMD Ryzen Threadripper PRO 5975WX processor of 32 cores, 384 GB of RAM, and two NVIDIA RTX A5000 GPU cards. The time of each 3D-RT simulation was measured and divided by the number of RX points, giving the average time needed for one RX location channel calculation. The reported runtime corresponds to the WIS ray-tracing execution time and excludes one-time environment generation and subsequent channel postprocessing. The $\mathbb{E}_{u}\!\! \left[\! NMSE^{\mathrm{(DT)}}_{u}\!\right]$ was calculated with respect to samples from S4 being our real channel estimate. The relation between channel estimation NMSE and computation time is shown in Fig.~\ref{fig:nmse_final_complex}, as a series "$\overline{NMSE}$ (0 km/h)" as for no RX movement, we assume $\mathbb{E}_{u}\!\! \left[\! NMSE^{\mathrm{(time)}}_{u}\!\right]=0$. It is visible that in general DT NMSE decreases as the calculation time increases. However, we can observe some outliers, i.e., 3D-RT configurations that for a given time budget result in much larger NMSE than adjacent (on the plot) solutions, i.e., S9-S17. Such outliers should not be used for DT creation. 
While in general NMSE drops for static scenario with computation time, it is optimal from (\ref{eq_NMSE_optimal}) perspective to select the most complex 3D-RT configuration. However, when non-zero RX speed is considered $\mathbb{E}_{u}\!\! \left[\! NMSE^{\mathrm{(time)}}_{u}\!\right]$ rises rapidly in time (see solid lines for two UE speeds). In such a case, the total NMSE $\overline{NMSE}$ has its minimum for much simpler 3D-RT configurations, i.e., S1  and S2 for UE speed of 1 km/h and 0.2 km/h, respectively. While this result should change over time as more powerful workstations or 3D-RT processing engines are published, as for now, the simplest 3D-RT configurations provide the lowest NMSE in real-time processing. This is still a very optimistic assessment, as in general, total calculation time should not only consider 3D-RT calculations but also some network optimization performed using the generated channel response. 

\begin{figure}[!t]
\centering
\includegraphics[trim={4cm 0cm 2cm 0cm}, clip,width=0.45\textwidth]{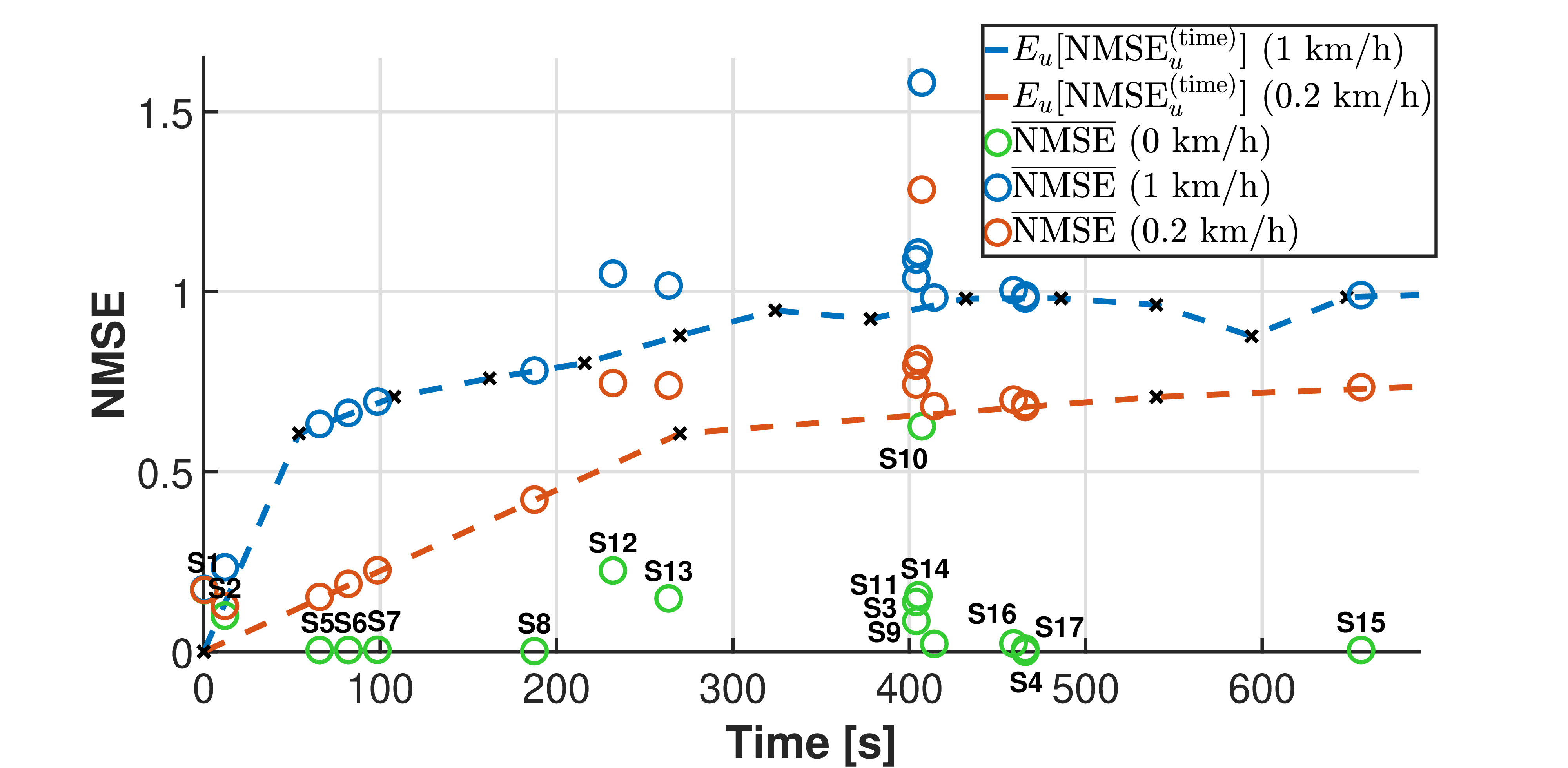}
\caption{NMSE of channel power gain $|{h}_{n,k,u}(t)|^2$ for: static scenario ($\mathbb{E}_{u}\!\! \left[\! NMSE^{\mathrm{(time)}}_{u}\!\right]=0$), RX moving with 0.2 km/h and 1 km/h. 
}
\label{fig:nmse_final_power}
\end{figure}

However, as mentioned above in Sec.~\ref{sec_methodology}, the complex channel coefficients may not always be the main purpose of DT deployment. For many applications, e.g., system-level optimization, the accurate estimation of channel power gain $|{h}_{n,k,u}(t)|^2$ can be the main DT goal. Thus the same analysis as in Fig.~\ref{fig:nmse_final_complex} was performed but using $|{h}_{n,k,u}(t)|^2$ instead of ${h}_{n,k,u}(t)$ with the results visible in Fig.~\ref{fig:nmse_final_power}. First, it is visible that while $\mathbb{E}_{u}\!\! \left[\! NMSE^{\mathrm{(DT)}}_{u}\!\right]$ (equivalent to the series "$\overline{NMSE}$ (0 km/h)"), shows some value difference with respect to Fig.~\ref{fig:nmse_final_complex} but the main trend remains the same, i.e., NMSE decreases with increasing computation time with some outliers visible. On the other hand, the error caused by real channel variation in time $\mathbb{E}_{u}\!\! \left[\! NMSE^{\mathrm{(time)}}_{u}\!\right]$ rises more gradually than in Fig.~\ref{fig:nmse_final_complex}. Obviously, it rises faster when a higher UE speed is assumed. In this case, the total NMSE $\overline{NMSE}$ has minima for 3D-RT configurations S2 and S3 for UE speed of 1 km/h and 0.2 km/h, respectively. Thus, we see that the kind of channel information needed from the DT impacts the optimal 3D-RT configuration.

On the other hand, recall that the above analysis refers to online RF-DT deployment. In some scenarios, if the range of UEs' movement is known, the channel data can be precalculated using some grid resolution and stored in the database, as in the Radio Environment Map (REM) concept~\cite{hoffmann2021frequency}, allowing the RF-DT to perform only look-up operations with negligible computation time.

\section{RF-DT vs 3GPP channel comparison}
\label{sec:3GPP}
An important aspect is the relationship between the obtained RF-DT results and the reference channel models, i.e., Urban Macro-cell (UMa) for our scenario, used by 3GPP~\cite{3gpp38901}. For comparison purposes, we used its implementation from QuaDRiGa~\cite{jaeckel2014quadriga} software. 
In contrast to deterministic 3D-RT methods, QuaDRiGa does not rely on detailed 3D geometry of the environment. Instead, it employs a geometry-based stochastic approach, generating channel impulse responses from probabilistic descriptions of scattering clusters, propagation delays, angles of arrival/departure, and mobility. While the result will be somewhat spatially consistent, it will be independent of the physical environment, e.g., the building's location. 
While the UMa was evaluated for both LOS and NLOS channels, for the DT, the configuration presented in Table~\ref{tab:simulation_parameters} was used. For a consistent comparison, the QuaDRiGa simulations use the same carrier frequency, bandwidth, antenna configuration, BS height, UE height, and TX-RX distances as the RF-DT scenario. For each RX location, 306 independent stochastic realizations are generated. The UMa LOS and NLOS profiles are evaluated separately rather than selected using the 3GPP LOS-probability model. 

\begin{figure}[!t]
\centering

\begin{subfigure}[b]{0.24\textwidth}
    \centering
    \includegraphics[trim={0cm 0cm 0cm 0cm}, clip, width=\linewidth]{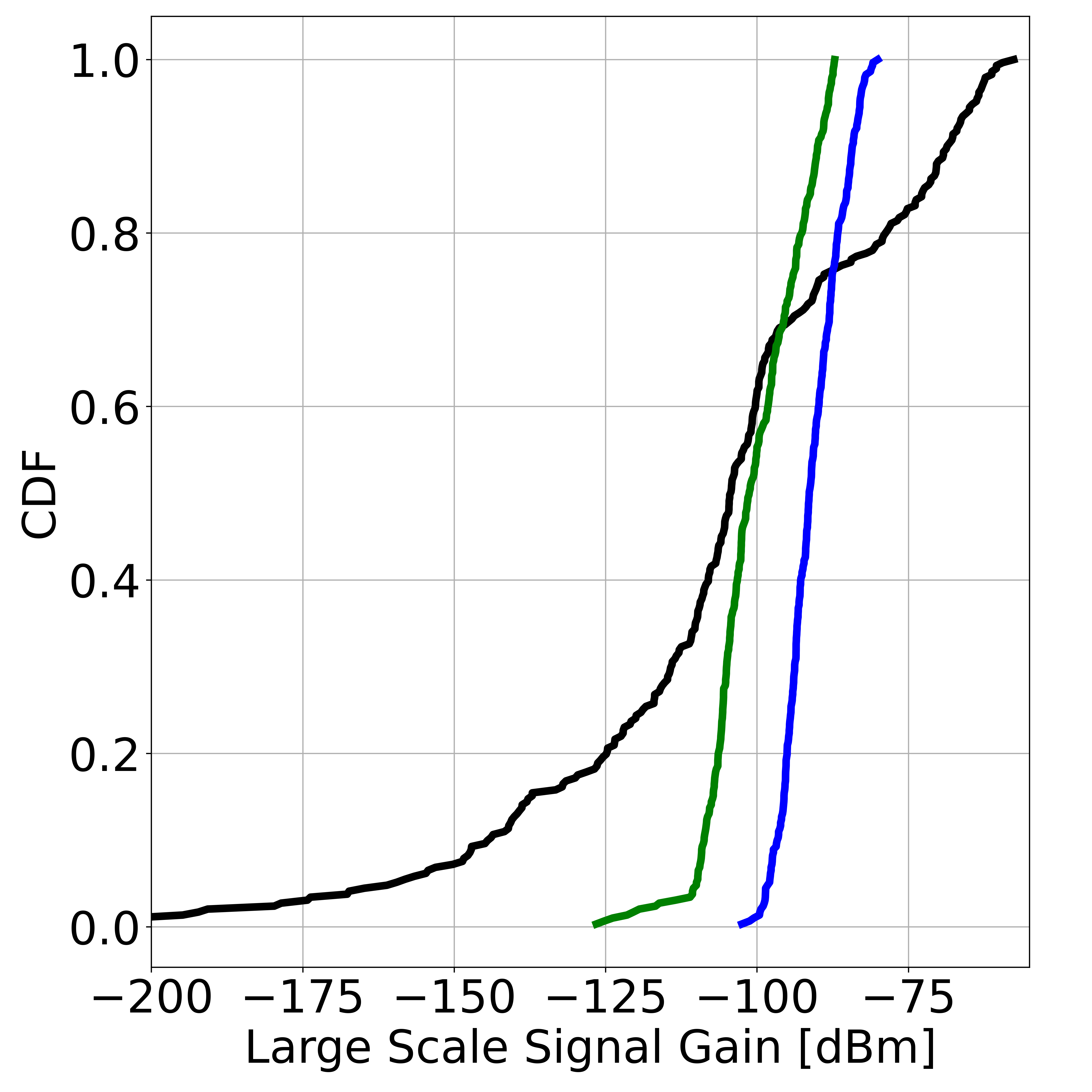}
    \caption{Large Scale Signal Gain}
    \label{fig:lssg_quadriga}
\end{subfigure}
\hfill
\begin{subfigure}[b]{0.24\textwidth}
    \centering
    \includegraphics[trim={0cm 0cm 0cm 0cm}, clip, width=\linewidth]{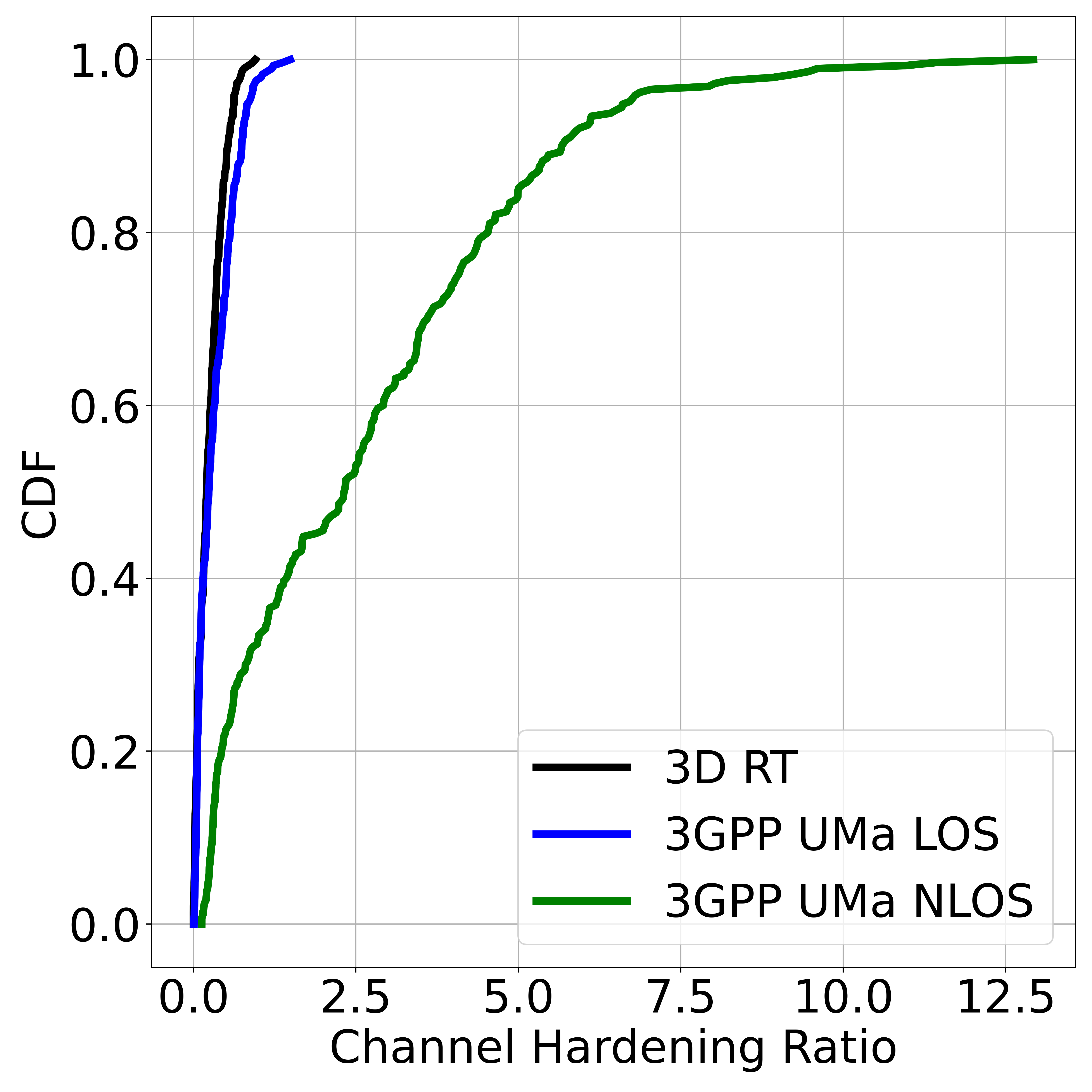}
    \caption{Channel Hardening Ratio}
    \label{fig:chr_quadriga}
\end{subfigure}
\caption{Results for 3GPP UMa channel and reference DT configuration.}
\label{fig:quadriga_results}
\end{figure}

Fig.~\ref{fig:lssg_quadriga} compares the CDFs of LSSG, showing more variability of the DT-based results. Around 25\% of UEs have higher LSSG than estimated by the UMa LOS channel, and around 70\% of UEs have channel gain lower than estimated by the UMa NLOS channel. The difference can be over 20 dB. This is a significant value, much higher than the error resulting from any 3D-RT configurations shown in Sec.~\ref{sec:3D-RT configuration}. This can be attributed to the lack of consideration of building structures in the UMa channel model, illustrating the benefits of environment-specific 3D-RT modeling for the considered deployment.
Moreover, using the UMa channel, the user has to select LOS or NLOS profiles correctly, introducing an additional source of potential error. 

In addition to LSSG analysis, we will focus on a CHR that is an important metric for MMIMO communications and takes into account small-scale fading characteristics between antennas and frequencies. The comparison of CDFs is shown in Fig.~\ref{fig:chr_quadriga}. As visible, all channel models exhibit typically much larger CHR than expected in the Rayleigh channel, i.e., 0.03, and LOS channel, i.e., 0, as discussed in Sec.~\ref{sec_CHR}. Most interestingly, while the 3D-RT-based DT results align well with UMa LOS results, with a median CHR around 0.25, the UMa NLOS achieves much larger values, i.e., in 60\% of locations above 1.2. Recall that outdoor measurements in~\cite{gunnarsson2020channel} revealed that this parameter is between 0.25 and 1.26, depending on the location. From this perspective, it is possible that the UMa NLOS channel overestimates this parameter. The measurement results are not obtained in the exact simulated environment and are therefore used as a reference range for the considered Massive MIMO metric rather than as point-by-point validation of the RF-DT.

\section{Conclusion}
\label{sec:Conclusions}
This work introduced an automated framework for constructing an RF-DT using 3D-RT and openly available maps. By combining WIS with OSM‑derived building models and additional representations of trees, vehicles, and humans, the framework enables realistic, spatially consistent multi‑antenna channel modeling for virtually any location. Extensive experiments allowed us to identify 3D-RT configurations that balance accuracy and computational cost. Notably, DS and the presence of trees were the primary factors affecting channel realism, while humans and cars contributed only minor variations.

We also proposed a method for selecting 3D-RT configurations under real‑time RF-DT constraints by decomposing the total channel error into modeling error and temporal aging. This analysis showed that, in many practical scenarios, simpler 3D-RT configurations yield the highest overall accuracy. For the considered urban scenario and evaluated metrics, deterministic modeling based on explicit representations of buildings, vehicles, and humans more closely reproduces the multipath sparsity observed in the measurement data. 



%





\ifCLASSOPTIONcaptionsoff
  \newpage
\fi



\bibliographystyle{IEEEtran}
\bibliography{IEEEabrv,bibtex/bib/IEEEexample}
%



%
\begin{IEEEbiography}[{\includegraphics[width=1in,height=1.25in,clip,keepaspectratio]{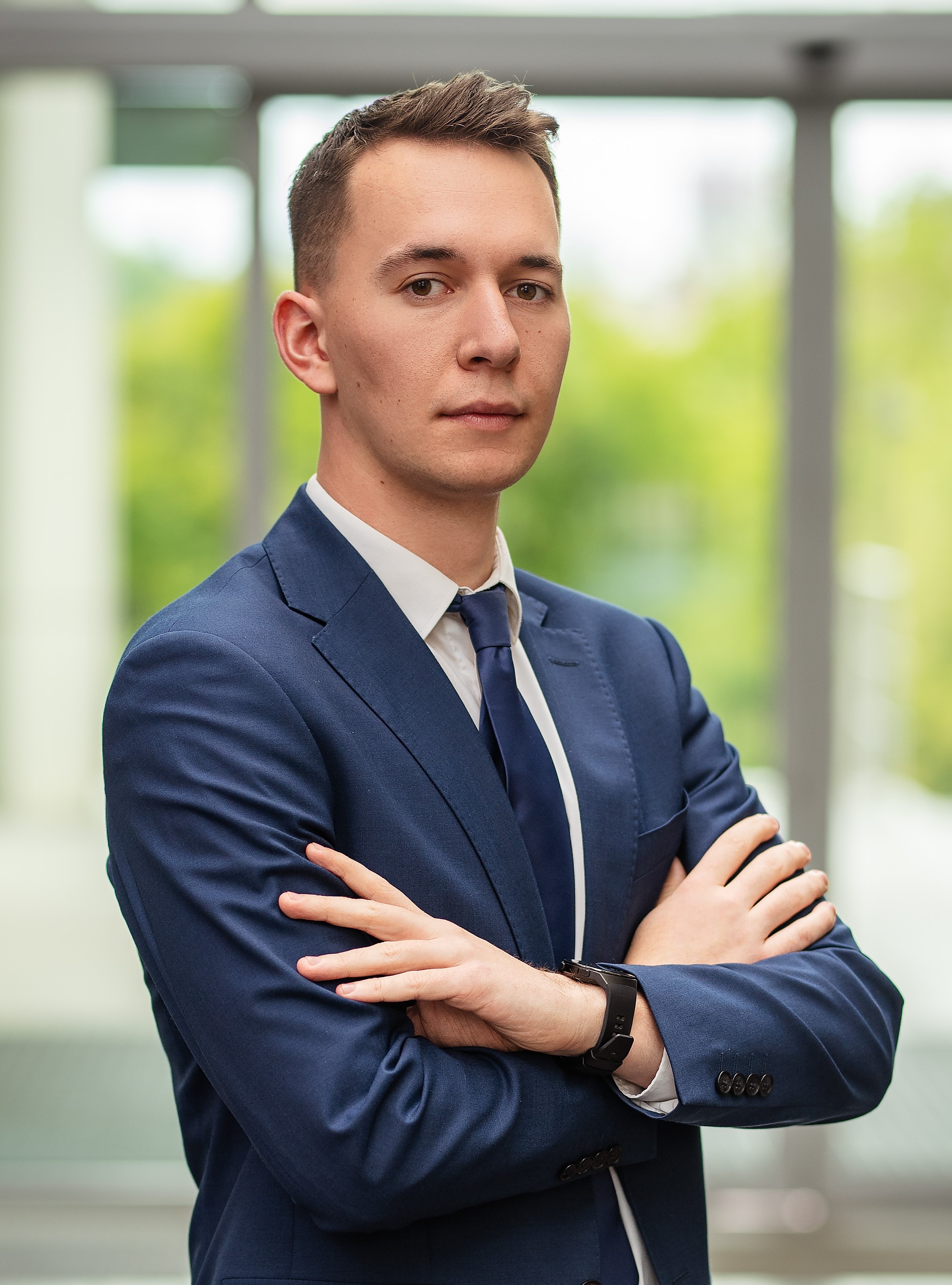}}]{Marcin Pakula} received the M.Sc. degree from Poznan University of Technology in 2025 and is currently pursuing his Ph.D. degree. He is also working as an R\&D Engineer at Rimedo Labs, where he contributes to the development of next-generation Open RAN solutions and intelligent network management. His research interests include MMIMO systems, advanced beamforming and precoding techniques, Open Radio Access Network architectures, and the Network Digital Twin paradigm for network modeling, simulation, and optimization. His current research focuses on digital twin-driven approaches for efficient resource allocation and performance evaluation in wireless networks.
\end{IEEEbiography}
\begin{IEEEbiography}[{\includegraphics[width=1in,height=1.25in,clip,keepaspectratio]{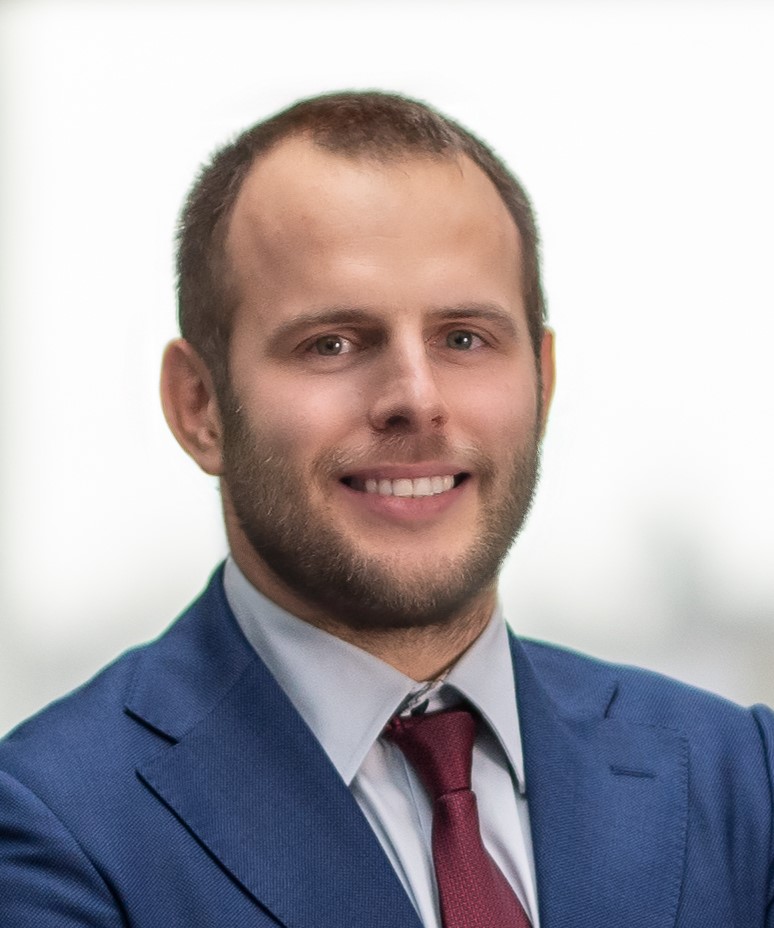}}]{Pawel Kryszkiewicz} received the Ph.D. and Postdoctoral degrees in telecommunications from Poznan University of
Technology (PUT), Poznan, Poland, in 2015 and 2022, respectively. He is currently an Associate Professor with the Institute of Communication and Computer Networks,
PUT. He is the Co-Founder and the Technical Director of RIMEDO Laboratories—the spin-off from PUT. He has been involved in several national
and international (including EU-funded) research projects. He is a Fulbright Alumnus of Worcester Polytechnic Institute, Worcester, MA, USA. He is the author of more than 100 research articles, two book chapters, and one book. His main research interests include multicarrier and multiantenna system design, green communications, O-RAN, and wireless systems optimization using Digital Twin technology.
\end{IEEEbiography}
\begin{IEEEbiography}[{\includegraphics[width=1in,height=1.25in,clip,keepaspectratio]{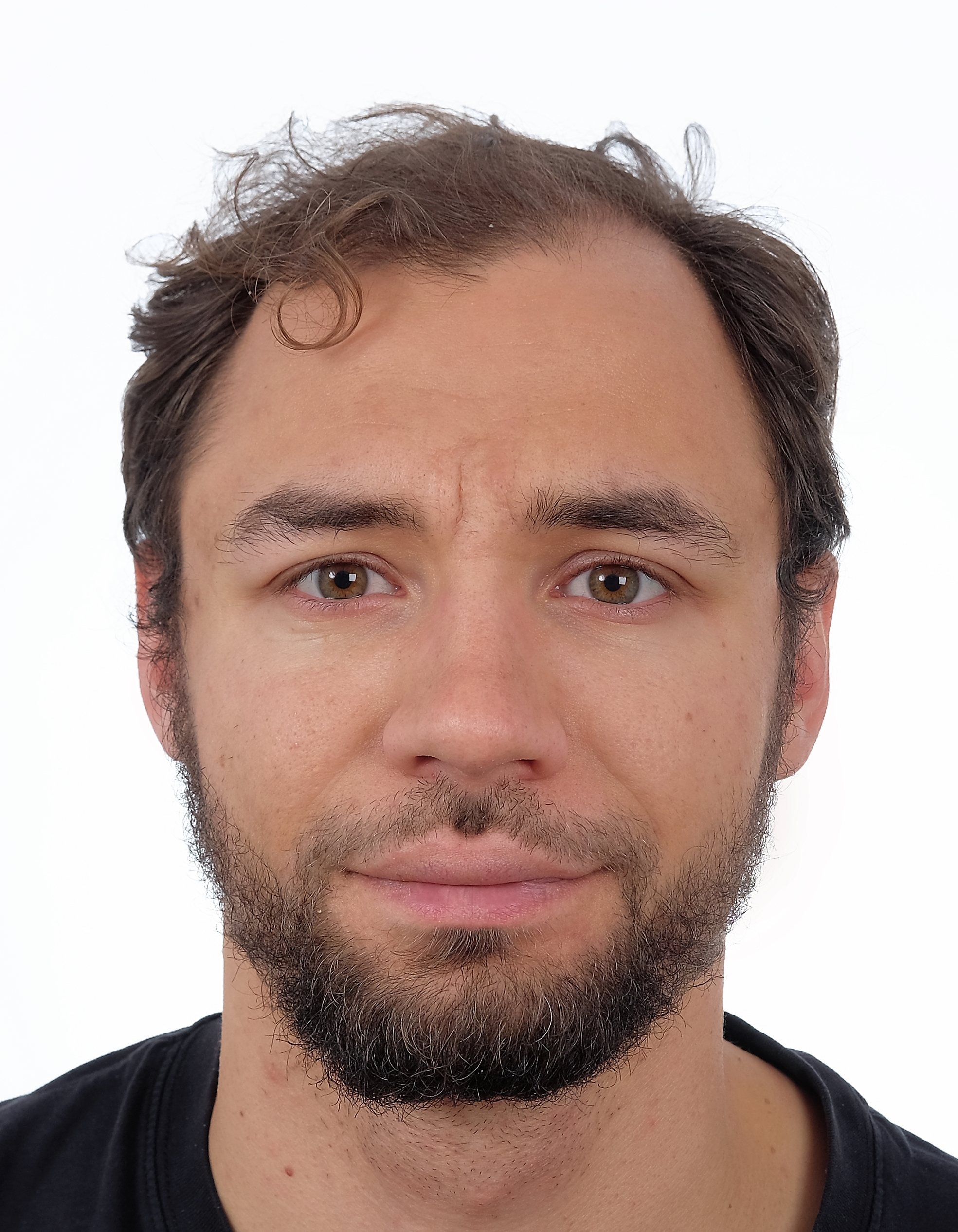}}]{Marcin Hoffmann} (Member, IEEE)  received the Ph.D. degree (Hons.) in electronics and telecommunication from the Poznań University of Technology in 2026, where he is currently working as a research and didactic assistant. He is also a Technical Solution Manager with Rimedo Labs, working on O-RAN software development solutions. His research interests are the utilization of machine learning and location-dependent information for the purpose of network management.
\end{IEEEbiography}




\end{document}